\documentclass[prd,floatfix,onecolumn,amsmath,amssymb,10pt]{revtex4}
\usepackage{newtxtext,newtxmath} 
\usepackage{graphicx,color,dcolumn,booktabs,bm}
\usepackage{subfigure}
\usepackage{amssymb}
\usepackage{longtable}
\usepackage{float}
\usepackage{indentfirst}
\usepackage{epsfig,gensymb,siunitx}
\usepackage{feynmf}   
\usepackage{epstopdf}   
\usepackage{slashed}  
\usepackage{cases}
\usepackage{xcolor}
\definecolor{navyblue}{RGB}{0,0,150}
\definecolor{CobaltBlue}{rgb}{0,0.28,.67}
\definecolor{maroon}{RGB}{139,25,150}
\usepackage{multirow}
\usepackage{float}
\usepackage{pgf}
\usepackage{graphicx,color,dcolumn,booktabs,bm}
\usepackage[colorlinks, citecolor=purple,anchorcolor=purple,menucolor=purple, linkcolor=purple,filecolor=purple,runcolor=purple,urlcolor=purple,frenchlinks=purple, urlcolor=purple]{hyperref}
\usepackage{orcidlink}
\usepackage{bbold}
\usetikzlibrary{decorations.markings}

\begin{document}
	\preprint{}
	
	\title{\color{navyblue}{Mechanical stability and energy structure of the proton from quark gravitational form factors}}
	
	\author{Z.~Asmaee$^{1}$\orcidlink{0000-0002-3357-0574}}
	\email{zahra.asmaee@ut.ac.ir}
	\thanks{Corresponding author}
	
	\author{K.~Azizi$^{1,2}$\orcidlink{0000-0003-3741-2167}}
	\email{kazem.azizi@ut.ac.ir}
	\thanks{Corresponding author}
	
	\affiliation{
		$^{1}$Department of Physics, \href{https://ut.ac.ir/en}{University of Tehran}, North Karegar Avenue, Tehran 14395-547, Iran\\
		$^{2}$Department of Physics, \href{https://www.dogus.edu.tr/en}{Dogus University}, Dudullu-\"{U}mraniye, 34775
		Istanbul,  T\"{u}rkiye}	
	
\begin{abstract}
We use the flavor-decomposed quark gravitational form factors (GFFs) of the proton from light-cone QCD sum rules to study how the quark sector of the energy--momentum tensor (EMT) contributes to the mechanical equilibrium of the proton, understood as the balance of internal forces and not as stability against decay. We derive the trace form factor for each flavor, split the quark energy into traceless and trace parts, and obtain a subsystem virial relation together with the local force density exerted by the gluons on the quarks. In this leading-order, valence-only calculation the quarks carry $0.807~\mathrm{GeV}$ of the proton energy, of which $0.545~\mathrm{GeV}$ is traceless. The net quark pressure, $-0.080~\mathrm{GeV}$, requires an outward gluon force with a radial moment of $0.240~\mathrm{GeV}$, peaking near $0.34$ fm. 
We also express the deeply virtual Compton scattering subtraction constant in terms of flavor-separated $D$-terms and show that the commonly used assumption $D^u=D^d$ can lead to a significant overestimation of $|D^{u+d}|$. 
The quark EMT is further classified according to the Hawking--Ellis scheme, and the energy conditions are examined. The Hawking--Ellis type and the null energy condition of a partial EMT are shown to be independent of its non-conserved form factor $\bar c$.
In the resolved region $r\gtrsim 0.06$ fm, the isoscalar quark tensor is classified as type I and satisfies the null, weak, and strong energy conditions up to $0.88$ fm, while the individual $d$-quark tensor exhibits type-IV behavior.
\end{abstract}
\maketitle
\section{Introduction}\label{Introduction}
The proton is the only stable hadron and the basic building block of visible matter. Yet its most basic properties are not simple consequences of its constituents. Only about $1\%$ of its mass comes from the masses of the light quarks. The rest arises from the dynamics of quantum chromodynamics (QCD): the kinetic and potential energy of quarks and gluons, and the trace anomaly~\cite{Ji:1994av,Yang:2018nqn,Ji:2021mtz,Lorce:2017xzd}. Likewise, the proton spin of $1/2$ receives contributions from the spin and orbital angular momentum of quarks and gluons~\cite{Ji:1996ek}. Explaining how mass, spin and internal forces emerge from QCD, and how they are distributed inside the proton, is a central goal of hadron physics. It is also a main motivation for current and future experimental programs~\cite{Burkert:2023wzr,AbdulKhalek:2021gbh}.

Electromagnetic form factors have long provided access to the distributions of electric charge and current inside the proton, including its charge radius~\cite{Xiong:2019umf,Federbush:1958zz, Bincer:1959tz, Ma:2002ir, Aliev:2008cs}. The gravitational form factors (GFFs), defined through the matrix elements of the energy--momentum tensor (EMT) between hadronic states~\cite{Kobzarev:1962wt,Pagels:1966zza}, provide analogous information on mass, momentum, angular momentum and internal stresses~\cite{Ji:1996ek,Polyakov:2002yz,Polyakov:2018zvc,Burkert:2023wzr}. The conserved EMT couples universally to all quarks and gluons. This makes the GFFs a unique window into the mechanical structure of hadrons.

Over the past decade, significant progress has been made in accessing the GFFs through several complementary approaches. The quark sector GFFs are related to the second Mellin moments of generalized parton distributions (GPDs)~\cite{Ji:1996ek,Ji:1996nm,Radyushkin:1997ki,Diehl:2003ny,Goeke:2001tz}, which are probed in deeply virtual Compton scattering (DVCS)~\cite{Burkert:2018bqq,Kumericki:2019ddg,Dutrieux:2021nlz,Burkert:2021ith,Burkert:2023atx}. Gluons do not couple to electromagnetic probes, so the gluon-sector GFFs are accessed through exclusive heavy-quarkonium production near threshold~\cite{Kharzeev:2021qkd,Mamo:2019mka,Hatta:2018ina,Boussarie:2020vmu,Wang:2022ndz}. The first extractions of the gluon GFFs used the GlueX and $J/\psi$--007 data at JLab~\cite{GlueX:2019mkq,Duran:2022xag,Mamo:2022eui}. Recent analyses of these data, using the GPD framework at next-to-leading order and incorporating lattice QCD input through Bayesian inference, have improved the extraction~\cite{Guo:2025jiz}. The $J/\psi$--007 Collaboration has further constrained the gluon form factor $C_g(t)$ by combining the electron and muon decay channels~\cite{007:2026dow}. Future measurements at JLab and at the Electron-Ion Collider (EIC) are expected to provide additional information~\cite{AbdulKhalek:2021gbh}.

On the theory side, lattice QCD provides first-principles determinations of both the quark and gluon GFFs~\cite{Shanahan:2018nnv,Pefkou:2021fni,Hackett:2023rif,Wang:2024lrm,Shanahan:2018pib,Alexandrou:2018xnp,Alexandrou:2020sml,Alexandrou:2017oeh,Yang:2018bft}. The gluon sector has also been studied with QCD sum rules (QCDSRs)~\cite{Asmaee:2026nhr}, holographic QCD~\cite{Mamo:2022eui} and continuum approaches~\cite{Tong:2021ctu,Tandy:2025tea}. Various phenomenological models have been used to study the GFFs and their spatial distributions~\cite{Chakrabarti:2020kdc,Neubelt:2019sou,Won:2023cyd,Won:2023zmf,Nair:2024fit,Yao:2024ixu,Goharipour:2025lep}. More recent light-front Hamiltonian calculations incorporate dynamical gluons and provide results for the proton mass decomposition and mechanical radii~\cite{Nair:2025sfr,Hu:2024edc,Sain:2025kup}.

Among the GFFs, the $D$-term is of particular interest because it encodes the internal mechanical structure of the nucleon and is often regarded as its last unknown global property~\cite{Polyakov:2018zvc,Polyakov:1999gs}. It determines the pressure distribution $p(r)$ and the shear force distribution $s(r)$, which characterize the balance of internal forces within the hadron.

The mechanical interpretation of these distributions is closely related to the stability of the hadron. In this context, ``stability'' has a precise mechanical meaning. Conservation of the total EMT leads to the von Laue condition, $\int d^3r\,p(r)=0$. Local criteria, such as a positive normal force~\cite{Polyakov:2002yz,Polyakov:2018zvc,Perevalova:2016dln,Lorce:2018egm}, imply a negative $D$-term. This mechanical notion of stability is distinct from the lifetime of the proton, which is governed by baryon-number conservation. A mechanically stable configuration can still decay, and the von Laue condition also holds for unstable states~\cite{Perevalova:2016dln}.

The picture becomes more subtle when the EMT is decomposed into its quark and gluon contributions. Neither contribution is separately conserved, since quarks and gluons exchange momentum. This decomposition introduces an additional form factor, $\bar c^a(t)$, subject to the constraint $\sum_a\bar c^a(t)=0$~\cite{Polyakov:2018zvc,Polyakov:2018exb,Hatta:2018sqd,Tanaka:2018nae,Lorce:2017xzd,Metz:2020vxd,Lorce:2021xku,Liu:2021gco,Won:2023cyd}. It describes the force that the quark and gluon subsystems exert on each other and is related to the trace anomaly and the decomposition of the proton mass~\cite{Ji:1994av,Yang:2018nqn,Lorce:2017xzd,Metz:2020vxd,Lorce:2021xku,Ji:2021mtz,Liu:2021gco,Wang:2024lrm}. Both its magnitude and sign remain under debate. Because of $\bar c^a(t)$, the stress tensor of an individual subsystem is not that of a mechanically closed system: its divergence equals the force density exerted by the other subsystem.

Building on these developments, the flavor-decomposed quark GFFs $A^j$, $J^j$, $D^j$ and $\bar c^j$ ($j=u,d,u+d,u-d$) of the proton were recently calculated using light-cone QCD sum rules (LCSR)~\cite{Dehghan:2025ncw}. This study extended earlier LCSR investigations of the GFFs of the nucleon, hyperons, $N(1535)$, $\Delta$ and the $N\to\Delta$ transition~\cite{Azizi:2019ytx,Anikin:2019kwi,Ozdem:2020ieh,Azizi:2020jog,Ozdem:2022zig,Dehghan:2023ytx}. LCSR is applicable at large momentum transfer and provides all four form factors for each flavor within a unified framework. The study also presented the corresponding energy, pressure and shear-force distributions, as well as the mass and mechanical radii. However, several questions arising from these results remain open. How is the quark energy divided between its traceless and trace parts? What force must the gluons exert on the quarks to balance the quark pressure? How reliable is the flavor-symmetry assumption used to extract $D^{u+d}$ from DVCS data? Finally, does the quark EMT describe ordinary matter in the relativistic sense?

The last question is motivated by the recent study of Dumitru and Noronha~\cite{Dumitru:2025gzc}. They showed that the Breit frame EMT reconstructed from lattice GFFs~\cite{Hackett:2023rif} belongs to the exotic Hawking--Ellis type IV (for classifications see Refs. \cite{Hawking:1973uf,Martin-Moruno:2018eil}) in the proton core, whereas ordinary matter is recovered only beyond a gravitational radius. This finding points to a breakdown of the classical mechanical description at short distances. LCSR directly probes large momentum transfer, where the structure of the core is most sensitive, so it offers a complementary perspective on this question.

We address these questions using the flavor-decomposed LCSR form factors of Ref.~\cite{Dehghan:2025ncw} . We extract further information on the mechanical structure of the quark sector from them, using exact relations derived from the parametrization of the matrix element wherever possible. We derive the trace form factor of each flavor and split the quark energy into traceless and trace parts. We obtain the subsystem virial relation and the local, flavor-resolved force density exerted by the gluons on the quarks. We express the DVCS subtraction constant through the flavor-separated $D$-terms and quantify the bias of the flavor-symmetric assumption as a function of $t$. Finally, we classify the quark EMT of each flavor according to Hawking and Ellis and test the energy conditions.

Several of the ingredients are established. The trace form factor, the virial relation of a subsystem and the role of $\bar c$ in the force between the quark and gluon sectors are known in general~\cite{Polyakov:2018exb,Lorce:2017xzd,Lorce:2021xku}. 
The flavor decomposition of $\bar c$, including its isovector part, and its interpretation in terms of internal forces have been studied in the chiral quark-soliton model~\cite{Won:2023cyd}, where the quark EMT is conserved and $\bar c^u=-\bar c^d$, so that $\bar c^{u+d}=0$. 
The relation between the DVCS subtraction constant and the $D$-term, and the flavor-symmetry assumption $d_1^u\simeq d_1^d$ that is used to extract $D^{u+d}$ in the large-$N_c$ limit, are discussed in Refs.~\cite{Polyakov:2018zvc,Dutrieux:2021nlz}, and lattice QCD indicates that flavor-separated information is needed for a clean extraction~\cite{Shanahan:2018nnv}. The Hawking--Ellis classification of the proton EMT was introduced in Ref.~\cite{Dumitru:2025gzc} for the total EMT with lattice form factors.

What is new here is the application of these tools to flavor-separated form factors from a QCDSR calculation, in which $\bar c^{u+d}$ does not vanish.
This gives three results. First, the traceless and trace energies and the force density are resolved by quark flavor, with a nonzero isoscalar force on the quarks.
Second, a quantitative, momentum-transfer dependent estimate of the bias of the flavor-symmetric assumption in the DVCS extraction of $D^{u+d}$ becomes possible.
Third, the Hawking--Ellis analysis is extended from the total EMT to the quark EMT and to individual flavors.
In this context, we note that the Hawking--Ellis type and the  null energy condition (NEC) of any partial EMT are independent of the non-conserved form factor $\bar c$.
The results  provide a complementary, large-$|t|$ view of the quark contribution to the mechanical structure of the proton. They quantify how far the flavor-symmetric assumption can be trusted when the pressure is extracted from DVCS data, within the truncation of the $D$-term to its first Gegenbauer coefficient..

The paper is organized as follows. Section~\ref{sec:framework} presents the theoretical definitions, the LCSR input and the approximations. Section~\ref{sec:trace} analyzes the traceless and trace parts of the quark energy and the force exerted by the gluons on the quarks. Section~\ref{sec:dvcs} uses the flavor-separated $D$-terms to quantify the bias of the flavor-symmetry assumption in the DVCS subtraction constant. Section~\ref{sec:ec} examines the Hawking--Ellis classification and the pointwise and averaged energy conditions~\cite{Hawking:1973uf,Lorce:2018egm,Dumitru:2025gzc}. The implications of these results for the mechanical stability of the proton, together with the main findings and conclusions of this work, are discussed in Sec.~\ref{sec:concl}.

\section{Theoretical basis of the analysis}\label{sec:framework}
This section presents the theoretical framework adopted in this work. We start with the parametrization of the proton GFFs and their connection to the mechanical properties of the proton, and then describe the LCSR input and the spatial resolution it allows.

\subsection{Gravitational form factors of the proton}\label{sec:gff}
Following Refs.~\cite{Polyakov:2018zvc,Burkert:2023wzr,Dehghan:2025ncw}, we parametrize the matrix element of the EMT of a subsystem $a$ ($a=q,g$) between proton states in terms of GFFs as
\begin{align}
	\langle p',s'|T^{a}_{\mu\nu}(x)|p,s\rangle
	= \bar u(p',s')\Big[\,A^{a}\,\frac{P_\mu P_\nu}{m}
	+ J^{a}\,\frac{i\big(P_\mu\sigma_{\nu\rho}+P_\nu\sigma_{\mu\rho}\big)\Delta^\rho}{2m}
	+ D^{a}\,\frac{\Delta_\mu\Delta_\nu-g_{\mu\nu}\Delta^2}{4m}
	+ \kappa\,m\,g_{\mu\nu}\,\bar c^{a}\Big]u(p,s)\ e^{i(p'-p)\cdot x},
	\label{eq:param}
\end{align}
where $u(p,s)$ is the proton spinor with momentum $p$ and spin $s$, normalized as $\bar u(p,s)u(p,s)=2m$, and the proton states are normalized as $\langle p'|p\rangle=2E(2\pi)^3\delta^3(\bm p'-\bm p)$. The four GFFs $A^{a}$, $J^{a}$, $D^{a}$ and $\bar c^{a}$ are functions of the squared momentum transfer $t$. The average and transferred four-momenta are $P=(p+p')/2$ and $\Delta=p'-p$, so that $t=\Delta^2$. We work with the metric $g_{\mu\nu}=\mathrm{diag}(1,-1,-1,-1)$ and take the proton mass to be $m=0.94~\mathrm{GeV}$.

The parameter $\kappa$ is a bookkeeping device introduced in this work. The physical EMT corresponds to $\kappa=1$, while $\kappa=0$ removes the non-conserved term proportional to $g_{\mu\nu}\bar c^{a}$ from the whole tensor. In the notation of Ref.~\cite{Dehghan:2025ncw}, the pressure that includes $\bar c$ corresponds to $\kappa=1$ and the pressure without $\bar c$ to $\kappa=0$. The quark flavors are labeled by $j=u,d,u+d,u-d$, and we omit the label when it is not needed.

An alternative parametrization uses the GFFs $A^{a}$ and $B^{a}$, which multiply the structures $\gamma_{\{\mu}P_{\nu\}}$ and $P_{\{\mu}i\sigma_{\nu\}\rho}\Delta^\rho/(2m)$, respectively, with $X_{\{\mu}Y_{\nu\}}\equiv\frac12\left(X_\mu Y_\nu+X_\nu Y_\mu\right)$. Let $S_{\mu\nu}\equiv i\big(P_\mu\sigma_{\nu\rho}+P_\nu\sigma_{\mu\rho}\big)\Delta^\rho/(2m)$ denote the structure multiplying $J^a$ in Eq.~\eqref{eq:param}. The Gordon identity~\cite{Asmaee:2025elo},
\begin{align}
	\bar u(p',s')\gamma^\mu u(p,s)=\bar u(p',s')\Big[\frac{P^\mu}{m}+\frac{i\sigma^{\mu\rho}\Delta_\rho}{2m}\Big]u(p,s),
	\label{eq:Gordon}
\end{align}
shows that $A^a\gamma_{\{\mu}P_{\nu\}}$ contributes $A^aP_\mu P_\nu/m+\frac12A^aS_{\mu\nu}$, while the $B^a$ term contributes $\frac12B^aS_{\mu\nu}$. Comparing with Eq.~\eqref{eq:param} gives $J^a=(A^a+B^a)/2$, i.e.
\begin{align}
	B^{a}(t)=2J^{a}(t)-A^{a}(t).
	\label{eq:B}
\end{align}

When summed over the quark flavors and the gluon contribution, the GFFs of the total EMT satisfy the momentum, spin and equivalence principle sum rules~\cite{Ji:1996ek,Teryaev:1999su,Burkert:2023wzr},
\begin{align}
	\sum_a A^{a}(0)=1,\qquad
	\sum_a J^{a}(0)=\frac12,\qquad
	\sum_a B^{a}(0)=0.
	\label{eq:sumrules}
\end{align}
In addition, conservation of the total EMT requires $\sum_a\bar c^{a}(t)=0$ for all $t$. These relations constrain only the sum over all contributions and do not impose the same conditions on the individual sectors. In particular, the values $A^{q}(0)$ and $J^{q}(0)$, as well as the function $\bar c^{q}(t)$, are not fixed by them for the quark sector alone. Moreover, the form factors of an individual sector depend on the renormalization scale and scheme, because quark and gluon operators mix under renormalization. Only the sums in Eq.~\eqref{eq:sumrules} and $\sum_a\bar c^{a}$ are scale independent. The quark form factors used here refer to $\mu=1$~GeV.

\subsection{Static EMT and mechanical properties of the proton}\label{sec:static}
In this subsection, we introduce the mechanical quantities of the proton and the role that each quark flavor plays in them. The form factors $A(t)$ and $J(t)$ are related to the distributions of mass (momentum) and spin, respectively. The $D(t)$ form factor determines the internal forces, namely the pressure and shear distributions. Its value at zero momentum transfer, the $D$-term, is not fixed by spacetime symmetries, unlike $A(0)$ and $J(0)$ of the total EMT~\cite{Polyakov:1999gs}. The pressure and shear forces balance each other inside the proton, and the conditions for this mechanical stability follow from the conservation of the total EMT and from local criteria such as a positive normal force~\cite{Polyakov:2018zvc,Lorce:2018egm}. For a single flavor or for the quark sector alone, the EMT is not conserved, and the form factor $\bar c(t)$ describes the force exchanged with the gluons, which we therefore keep explicitly.

The parametrization~\eqref{eq:param} provides a convenient starting point for studying the spatial structure of the proton. In the Breit frame, the static EMT is obtained from the three-dimensional Fourier transform of the matrix element~\cite{Polyakov:2002yz,Polyakov:2018zvc},
\begin{align}
	T^{a}_{\mu\nu}(\bm r)
	=\int\frac{d^3\Delta}{(2\pi)^3\,2E}\,
	e^{-i\bm\Delta\cdot\bm r}\,
	\langle p'|T^{a}_{\mu\nu}(0)|p\rangle,
\end{align}
where $P^\mu=(E,\bm 0)$, $\Delta^\mu=(0,\bm\Delta)$, $\bm\Delta=\bm p'-\bm p$, and $t=-\bm\Delta^2$. In the following, we consider the quark contribution to the EMT and omit the label $a=q$ for simplicity. For a function $f(t)$, we denote its three-dimensional Fourier transform by
\begin{align}
	\widetilde f(r)\equiv\big[f\big]_{\rm FT}
	=\frac{1}{2\pi^2 r}\int_0^\infty dk\,k\sin(kr)\,f(-k^2),
	\qquad
	\int d^3r\,\widetilde f(r)=f(0).
	\label{eq:FT}
\end{align}
These Breit-frame densities have interpretational ambiguities because the Compton wavelength of the proton, $\hbar c/m\simeq 0.21$~fm, is not negligible compared with its characteristic size~\cite{Jaffe:2020ebz,Epelbaum:2022fjc,Freese:2021czn,Freese:2022yur}. We therefore regard them as well-defined mathematical quantities associated with a given EMT, while keeping this limitation in mind, and we recall it where the results depend on it.

The components of the static EMT determine the energy density and the mechanical properties of the proton (see Appendix~\ref{app:Breit}). The energy density is $\varepsilon(r)=T_{00}(\bm r)$, and the isotropic pressure is $p(r)=\frac13T_{ii}(\bm r)$, where the spatial index $i$ is summed over. With the metric $(+,-,-,-)$, one has $T_{00}=T^{00}$ and $T_{ij}=T^{ij}$. These quantities are given by
\begin{align}
	\varepsilon(r)&=\Big[\,m\big(A+\kappa\bar c\big)
	-\frac{t}{4m}\big(A-2J+D\big)\Big]_{\rm FT},
	\nonumber\\[3pt]
	p(r)&=\Big[\frac{t}{6m}D\Big]_{\rm FT}
	-\kappa\,m\,\widetilde{\bar c}(r).
	\label{eq:epsp}
\end{align}
The spatial stress tensor of a spherically symmetric system can be decomposed as~\cite{Polyakov:2002yz,Polyakov:2018zvc,Boffi:2007yc},
\begin{align}
	T_{ij}(\bm r)
	=\Big(\hat r_i\hat r_j-\tfrac13\delta_{ij}\Big)s(r)
	+\delta_{ij}\,p(r),
\end{align}
where $s(r)$ is the shear force density. The radial (normal) and tangential pressures are given by $p_r=p+\frac23s$ and $p_t=p-\frac13s$, respectively, so that $s=p_r-p_t$ and $p=(p_r+2p_t)/3$. Their expressions are
\begin{align}
	p_r(r)&=\frac{\widetilde D'(r)}{2mr}
	-\kappa\,m\,\widetilde{\bar c}(r),
	\nonumber\\[3pt]
	p_t(r)&=\frac{1}{4m}\left[
	\widetilde D''(r)+\frac{\widetilde D'(r)}{r}\right]
	-\kappa\,m\,\widetilde{\bar c}(r),
	\nonumber\\[3pt]
	s(r)&=p_r(r)-p_t(r).
	\label{eq:prpt}
\end{align}
Here, the primes on $\widetilde D$ denote derivatives with respect to $r$, and $p_r(r)$ corresponds to the normal force $F_\parallel$ introduced in Ref.~\cite{Dehghan:2025ncw}. The terms proportional to $\bar c$ are absent for the total EMT, where $\sum_a\bar c^a=0$, and appear only in the EMT of a single subsystem~\cite{Polyakov:2018exb,Lorce:2017xzd,Lorce:2021xku,Won:2023cyd}.

The integrals of the energy density and the pressure follow from Eq.~\eqref{eq:FT} and the relation $\int d^3r\,[tD]_{\rm FT}=0$:
\begin{align}
	&\int d^3r\,\varepsilon(r)=m\big[A(0)+\kappa\bar c(0)\big],
	\nonumber\\[3pt]
	&\int d^3r\,p(r)=-\kappa\,m\,\bar c(0).
	\label{eq:integrals}
\end{align}
For $\kappa=0$, the pressure integrates to zero, which is the von Laue condition~\cite{Laue:1911lrk,Polyakov:2002yz,Polyakov:2018zvc}.

The off-diagonal components of the EMT describe the energy flow inside the proton. For a proton polarized along the $\hat z$ direction with spin projection $+1/2$, the energy flux is~\cite{Polyakov:2002yz,Dumitru:2025gzc,Ji:2021mfb},
\begin{align}
	T^{0i}(\bm r)=\frac12\,\widetilde J'(r)\,
	(\hat{\bm r}\times\hat{\bm z})^i,
	\qquad T_{0i}=-T^{0i}.
	\label{eq:flux}
\end{align}
The angular momentum density $\rho_J(r)$ is defined as the angular average of the $z$ component of $\bm r\times\bm T^0$~\cite{Polyakov:2002yz,Lorce:2017wkb}, where $\bm T^0$ has components $T^{0i}$. Since
$\big[\bm r\times(\hat{\bm r}\times\hat{\bm z})\big]_z=-r\sin^2\theta$
and $\langle\sin^2\theta\rangle=2/3$, one obtains
\begin{align}
	\rho_J(r)=-\frac13\,r\,\widetilde J'(r),
	\qquad
	\int d^3r\,\rho_J(r)=J(0).
	\label{eq:rhoJ}
\end{align}
Finally, the divergence of the spatial stress tensor is determined by the $\bar c$ form factor:
\begin{align}
	\partial_i T_{ij}(\bm r)
	=-\kappa\,m\,\partial_j\widetilde{\bar c}(r).
	\label{eq:div}
\end{align}
This relation distinguishes the conserved total EMT from the EMT of an individual quark or gluon subsystem~\cite{Polyakov:2018exb,Lorce:2017xzd,Lorce:2021xku}. For $\kappa=0$, the divergence vanishes, and the corresponding tensor is conserved. For the physical quark EMT ($\kappa=1$), the divergence is nonzero. Its right-hand side represents the force density associated with the exchange of momentum between the quark and gluon sectors (Sec.~\ref{sec:trace}). For the total EMT, the quark and gluon contributions to $\bar c$ cancel, and the divergence vanishes.

\subsection{Input GFFs}\label{sec:input}
The numerical analysis of the proton's mechanical properties requires the GFFs over a range of momentum transfers. For this purpose, we use the $p$-pole parametrizations
\begin{align}
	G(t)=\frac{G(0)}{(1-g_p\,t)^{p}},
	\label{eq:ppole}
\end{align}
obtained in Ref.~\cite{Dehghan:2025ncw}. The parameters $G(0)$, $g_p$ and $p$ depend on the form factor $G=A,J,D,\bar c$ and on the channel $j=u,d,u+d,u-d$, and are given in Table~\ref{tab:input}. 
The LCSR analysis employs the nucleon distribution amplitudes of Braun et al.~\cite{Braun:2000kw,Braun:2006hz} up to twist six, a general Ioffe-type nucleon interpolating current~\cite{Ioffe:1981kw}, and the nucleon residue obtained from a two-point QCD sum rule (QCDSR)~\cite{Aliev:2011ku}. The sum rules are constructed within the standard QCDSR framework~\cite{Shifman:1978bx,Balitsky:1988fi}.
The four channels $u$, $d$, $u+d$ and $u-d$ were fitted independently, so the $u\pm d$ fits are not exactly the sum and difference of the $u$ and $d$ fits at $t\neq0$.  The GFFs are extracted in the window $1\leq -t\leq10~\mathrm{GeV}^2$, then extrapolated to the whole region using $p$-pole parametrizations as above.
\begin{table}[H]
	\centering
	\renewcommand{\arraystretch}{1.3}
	\setlength{\tabcolsep}{14pt}
	\caption{Values of the $p$-pole fit parameters for the LCSR quark GFFs  \cite{Dehghan:2025ncw}.}
	\label{tab:input}
	\begin{tabular}{lccc|lccc}
		\hline\hline
		GFF & $G(0)$ & $g_p\,[\mathrm{GeV}^{-2}]$ & $p$ & GFF & $G(0)$ & $g_p\,[\mathrm{GeV}^{-2}]$ & $p$ \\
		\hline
		$A^{u}$ & $0.593$ & $0.436$ & $3.260$ & $A^{u+d}$ & $0.773$ & $0.429$ & $3.290$ \\
		$A^{d}$ & $0.181$ & $0.405$ & $3.403$ & $A^{u-d}$ & $0.412$ & $0.449$ & $3.208$ \\
		$J^{u}$ & $0.195$ & $0.678$ & $2.695$ & $J^{u+d}$ & $0.330$ & $0.658$ & $2.675$ \\
		$J^{d}$ & $0.135$ & $0.625$ & $2.68$  & $J^{u-d}$ & $0.06$  & $0.71$  & $3.19$ \\
		$D^{u}$ & $-1.300$ & $1.067$ & $2.520$ & $D^{u+d}$ & $-2.36$ & $0.808$ & $3.101$ \\
		$D^{d}$ & $-1.064$ & $0.548$ & $4.188$ & $D^{u-d}$ & $-0.236$ & $0.892$ & $2.003$ \\
		$\bar c^{u}$ & $-0.0240$ & $0.116$ & $3.96$ & $\bar c^{u+d}$ & $0.0850$ & $0.224$ & $3.74$ \\
		$\bar c^{d}$ & $0.1090$ & $0.328$ & $2.47$ & $\bar c^{u-d}$ & $-0.1330$ & $0.172$ & $3.68$ \\
		\hline\hline
	\end{tabular}
\end{table}


\section{Energy decomposition and quark--gluon force balance}\label{sec:trace}
In this section, we separate the quark energy into traceless and trace parts using the trace of the EMT, and we derive the force that the gluons exert on the quarks, which is encoded in $\bar c$. We use the flavor label $j=u,d,u+d,u-d$ and the parametrization~\eqref{eq:param} with the bookkeeping parameter $\kappa$.

\subsection{Trace of the EMT}\label{sec:trace1}
The trace form factor is known~\cite{Lorce:2017xzd,Hatta:2018sqd,Metz:2020vxd,Wang:2024lrm}. We derive it here in the present parametrization, including the bookkeeping parameter $\kappa$.
The trace of the EMT is obtained by contracting Eq.~\eqref{eq:param} with $g^{\mu\nu}$. The four structures contract as
\begin{align}
	g^{\mu\nu}P_\mu P_\nu=P^2,\qquad
	g^{\mu\nu}\big(P_\mu\sigma_{\nu\rho}+P_\nu\sigma_{\mu\rho}\big)=2P^\mu\sigma_{\mu\rho},\qquad
	g^{\mu\nu}\big(\Delta_\mu\Delta_\nu-g_{\mu\nu}\Delta^2\big)=-3t,\qquad
	g^{\mu\nu}g_{\mu\nu}=4,
\end{align}
so that
\begin{align}
	\langle p'|T^{j\,\mu}{}_{\mu}|p\rangle
	=\bar u(p')\Big[
	\frac{A^j}{m}P^2
	+\frac{J^j}{m}P^\mu i\sigma_{\mu\rho}\Delta^\rho
	-\frac{3t}{4m}D^j
	+4\kappa m\bar c^j
	\Big]u(p).
\end{align}
Since $p^2=p'^2=m^2$, one has $P^2=m^2-t/4$. Using the Gordon identity from Eq.~\eqref{eq:Gordon} together with $\bar u(p')\slashed P u(p)=m\,\bar u(p')u(p)$, we obtain
\begin{align}
	P^\mu\,\bar u(p')i\sigma_{\mu\rho}\Delta^\rho u(p)=\big(2m^2-2P^2\big)\bar u(p')u(p)=\frac t2\,\bar u(p')u(p).
\end{align}
Consequently, the trace matrix element takes the form
\begin{align}
	\langle p'|T^{j\,\mu}{}_{\mu}|p\rangle=\bar u(p')\,G^j_S(t)\,u(p),
\end{align}
with the trace form factor
\begin{align}
	G^j_S(t)&=m\left[A^j(t)+\frac{t}{4m^2}B^j(t)-\frac{3t}{4m^2}D^j(t)+4\kappa\bar c^j(t)\right],
	\nonumber\\[3pt]
	G^j_S(0)&=m\big[A^j(0)+4\kappa\bar c^j(0)\big],
	\label{eq:GS}
\end{align}
where $B^j=2J^j-A^j$ was used. For the sum over all constituents the sum rules give $\sum_aG^a_S(0)=m\big[\sum_aA^a(0)+4\sum_a\bar c^a(0)\big]=m$, as required by $\langle p|T^\mu{}_\mu|p\rangle=2m^2$.

In the chiral limit adopted in Ref.~\cite{Dehghan:2025ncw}, the classical trace of the quark EMT vanishes. A nonzero $G^q_S(0)$ therefore reflects quantum contributions to the
trace of the renormalized quark EMT. Its separation into quark and gluon parts depends on the renormalization scheme, whereas the total trace is scheme independent~\cite{Hatta:2018sqd,Tanaka:2018nae,Metz:2020vxd,Liu:2021gco}.
	
\subsection{Local identities and energy decomposition}\label{sec:energy}
The trace of the EMT connects the energy density and the pressure in the Breit frame. Expanding Eq.~\eqref{eq:epsp}, the $D$-terms of $\varepsilon-3p$ add up to $-3tD/(4m)$, the $\bar c$ terms to $4\kappa m\bar c$, and the remaining terms to $\frac{t}{4m}B$. This gives the local identities
\begin{align}
	\varepsilon(r)-3p(r)&=\big[G_S(t)\big]_{\rm FT},
	\nonumber\\[3pt]
	\varepsilon(r)+p(r)&=\Big[mA-\frac{t}{4m}\big(A-2J\big)-\frac{t}{12m}D\Big]_{\rm FT}.
	\label{eq:local}
\end{align}
The first identity is the spatial form of $T^\mu{}_\mu=T_{00}-T_{ii}$ and provides a check of the Breit frame expressions. The second shows that $\varepsilon+p$ does not depend on $\bar c$, because $\bar c$ enters $\varepsilon$ and $p$ with opposite signs.

To separate the energy density into traceless and trace parts, we write
\begin{align}
	T^{\mu\nu}=\bar T^{\mu\nu}+\frac14g^{\mu\nu}T^\alpha{}_\alpha,
\end{align}
where $\bar T^{\mu\nu}$ is traceless. The $00$ components of the two terms give
\begin{align}
	\varepsilon_{\rm tl}(r)&=\frac34\big[\varepsilon(r)+p(r)\big],
	\nonumber\\[3pt]
	\varepsilon_{\rm tr}(r)&=\frac14\big[\varepsilon(r)-3p(r)\big],
	\label{eq:etltr}
\end{align}
where the subscripts $\mathrm{tl}$ and $\mathrm{tr}$ refer to the traceless and trace parts of the EMT, respectively. The traceless part is therefore determined by $\varepsilon+p$, and the trace part by $G_S(t)$. This is the decomposition of the energy proposed by Ji~\cite{Ji:1994av,Ji:2021mtz}, applied here to the quark channels. The integrals of $\varepsilon$ and $p$ are those of Eq.~\eqref{eq:integrals}. They are the forward-limit relations known from the mass decomposition~\cite{Lorce:2017xzd,Lorce:2021xku,Burkert:2023wzr}, in which $U^j=\int d^3r\,\varepsilon^j=m\big[A^j(0)+\kappa\bar c^j(0)\big]$ is the internal energy and $W^j=\int d^3r\,p^j=-\kappa\,m\,\bar c^j(0)$ the pressure--volume work of channel $j$. Using $\int d^3r\,\widetilde f(r)=f(0)$ and $\int d^3r\,[tf]_{\rm FT}=0$, the integrals of the two parts are
\begin{align}
	\int d^3r\,\varepsilon^j_{\rm tl}(r)
	&=\frac34\,m\,A^j(0),
	\nonumber\\[3pt]
	\int d^3r\,\varepsilon^j_{\rm tr}(r)
	&=m\Big[\frac14A^j(0)+\kappa\bar c^j(0)\Big]
	\overset{\kappa=1}{=}\frac14\,G^j_S(0).
	\label{eq:integrals_tl}
\end{align}
where the last equality follows from Eq.~\eqref{eq:GS} for $\kappa=1$.

The traceless quark contribution, $\frac34mA^q(0)$, is the quark term of Ji's mass decomposition in the chiral limit~\cite{Ji:1994av,Ji:2021mtz}. The relation $\int d^3r\,p^j=-\kappa\,m\,\bar c^j(0)$ in Eq.~\eqref{eq:integrals} is the virial theorem of an individual subsystem: the volume integral of its pressure is fixed by the corresponding $\bar c$ form factor. It has been interpreted as pressure-volume work~\cite{Lorce:2017xzd,Lorce:2021xku}. For the total EMT the quark and gluon contributions to $\bar c$ cancel, and the relation reduces to the von Laue condition~\cite{Laue:1911lrk,Polyakov:2018zvc}. Lorc\'e has argued that splitting the quark and gluon EMTs into traceless and trace parts mixes the mass budget with the pressure--volume work budget~\cite{Lorce:2017xzd}. We therefore list the energy $\int d^3r\,\varepsilon^j$ and the pressure integral $\int d^3r\,p^j$ separately in Table~\ref{tab:sec3}.

\begin{figure}[H]
	\centering\includegraphics[width=\textwidth]{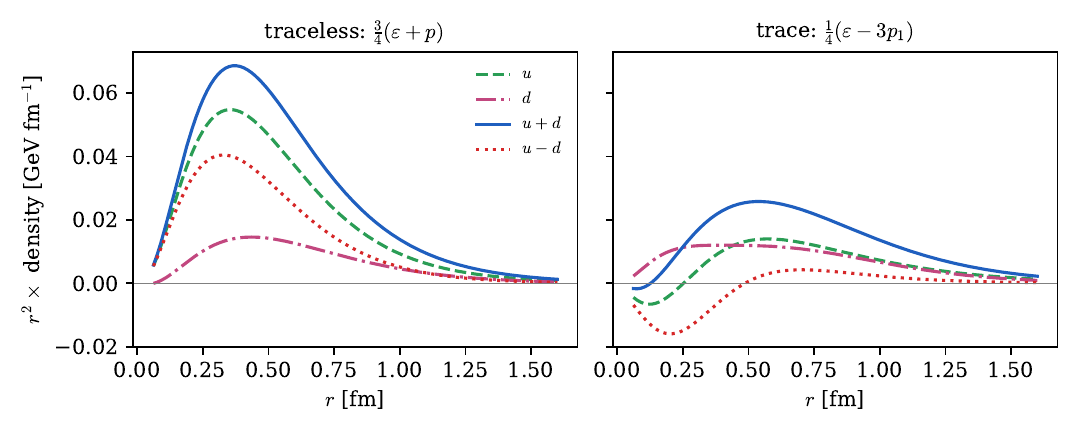}
	\caption{Traceless (left) and trace (right) contributions to the quark energy density, multiplied by $r^2$, for the $u$, $d$, $u+d$ and $u-d$ channels at $\kappa=1$. The traceless contribution is independent of $\bar c$.}
	\label{fig:split}
\end{figure}

The integrated quantities are listed in Table~\ref{tab:sec3}, and their spatial dependence is shown in Fig.~\ref{fig:split}. The quarks carry $0.807$~GeV of the proton energy, of which $0.545$~GeV is traceless and $0.262$~GeV belongs to the trace part. These numbers refer to a leading-order, valence-only calculation, and the quark energy is large compared with typical quark momentum fractions from lattice QCD, as discussed below. The relative sizes of the two parts differ between flavors. For the $d$ quark the trace part ($0.145$~GeV) exceeds the traceless part ($0.128$~GeV), mainly because of the large positive value of $\bar c^d(0)$. In Fig.~\ref{fig:split}, the traceless densities of all channels are positive and those of $u+d$ peak at $r\simeq0.35$~fm. The trace densities of $u$ and $u-d$ are negative at small $r$, that of $d$ is positive, and that of $u+d$ is small at short distances and peaks at $r\simeq0.5$~fm.

\begin{table}[H]
	\centering
	\renewcommand{\arraystretch}{1.3}
	\setlength{\tabcolsep}{10pt}
	\caption{Integrated energy and pressure contributions at $t=0$ for $\kappa=1$. Energies and pressure integrals are given in GeV. The sum of the quark ($u+d$) and gluon contributions satisfies $m(A+\bar c)=G_S(0)=m=0.940$~GeV.}
	\label{tab:sec3}
	\begin{tabular}{lrrrrrrrrr}
		\hline\hline
		& $A(0)$ & $J(0)$ & $B(0)$ & $\bar c(0)$
		& $m(A{+}\bar c)$ & $\tfrac34mA$
		& $m(\tfrac A4{+}\bar c)$ & $G_S(0)$
		& $\int d^3r\,p_{\kappa=1}$\\
		\hline
		$u$   & 0.593 & 0.195 & $-0.203$ & $-0.024$ & 0.535 & 0.418 & 0.117 & 0.467 & $+0.023$\\[3pt]
		$d$   & 0.181 & 0.135 & $+0.089$ & $0.109$  & 0.273 & 0.128 & 0.145 & 0.580 & $-0.102$\\[3pt]
		$u+d$ & 0.773 & 0.330 & $-0.113$ & $0.085$  & 0.807 & 0.545 & 0.262 & 1.046 & $-0.080$\\[3pt]
		$u-d$ & 0.412 & 0.060 & $-0.292$ & $-0.133$ & 0.262 & 0.290 & $-0.028$ & $-0.113$ & $+0.125$\\[3pt]
		\hline
		$g$ & 0.227 & 0.170 & $+0.113$ & $-0.085$ & 0.133 & 0.160 & $-0.027$ & $-0.106$ & $+0.080$\\[3pt]
		\hline\hline
	\end{tabular}
\end{table}

The gluon row of Table~\ref{tab:sec3} is not taken from a gluon calculation. It follows from the sum rules $\sum_aA^a(0)=1$, $\sum_aJ^a(0)=\frac12$ and $\sum_a\bar c^a(0)=0$, assuming that the isoscalar quarks $u+d$ and the gluons are the only contributions and neglecting sea quarks. The isoscalar trace form factor at zero momentum transfer, $G_S^{u+d}(0)=0.94\times(0.773+4\times0.085)\simeq1.046$~GeV, is larger than the proton mass. Since the total trace is fixed by the proton mass, the gluon contribution obtained in this way must be negative,
\begin{equation}
	G_S^g(0)=m\big[A^g(0)+4\bar c^g(0)\big]=0.94\times(0.227-0.340)\simeq-0.106~\mathrm{GeV},
\end{equation}
with $A^g(0)=1-A^{u+d}(0)=0.227$ and $\bar c^g(0)=-\bar c^{u+d}(0)=-0.085$. The momentum fraction $A^g(0)=0.227$ implied by the sum rule is well below the gluon momentum fraction of about $0.5$ found in lattice QCD~\cite{Hackett:2023rif}, although the two refer to different scales. This is consistent with the comparison of $A^{u+d}(0)$ and $A^{u-d}(0)$ with lattice results below, which suggests that the quark momentum fraction of the present input is too large.

\vspace{0.2cm}
\textbf{{Comparison with other determinations:}}
The magnitude and sign of $\bar c^q(0)$ depend on the theoretical framework and the input, and the determinations below refer to different scales and schemes, so the comparison is qualitative. The instanton-vacuum estimate of Polyakov and Son gives $\bar c^{u+d}(0)\approx1.4\times10^{-2}$ at $\mu^2\sim0.4$~GeV$^2$~\cite{Polyakov:2018exb}. It has the same sign as our result but is considerably smaller. The lattice-based determination of Liu gives $\bar c^{u+d}(0)=-0.124(3)$ at $\mu=2$~GeV~\cite{Liu:2021gco}, and Hatta, Rajan and Tanaka obtain a negative asymptotic value~\cite{Hatta:2018sqd}. Both have the opposite sign to our result. In the pion mean-field approach, the single-flavor values are $\bar c^u(0)\approx-0.04$ and $\bar c^d(0)\approx+0.04$, giving $\bar c^{u+d}(0)\approx0$~\cite{Won:2023cyd}. The signs of the single-flavor values agree with those obtained here, although the magnitude of $\bar c^d(0)$ differs and the isoscalar value is much smaller.

The momentum fraction $A^{u+d}(0)=0.773$ at $\mu=1$~GeV is larger than the lattice value $0.510(25)$ at $\mu=2$~GeV, which includes the strange quark~\cite{Hackett:2023rif}, and than the continuum Schwinger-function value $0.584(13)$ at $\mu=2$~GeV, which includes all quark flavors~\cite{Yao:2024ixu}. These values are compiled in Ref.~\cite{Dehghan:2025ncw}. For the singlet quantity $A^{u+d}(0)$ the comparison also involves different scales. A quantitative comparison therefore requires leading-order singlet evolution, which mixes quark and gluon contributions and reduces the quark momentum fraction.

A particularly relevant comparison is the isovector momentum fraction. Our value $A^{u-d}(0)=0.412$ is more than twice the lattice result $\langle x\rangle_{u-d}=0.173(14)(07)$ at $\mu=2$~GeV~\cite{Mondal:2020ela}; see also Ref.~\cite{Alexandrou:2019ali}. Leading-order evolution from $1$ to $2$~GeV is estimated to reduce a non-singlet second moment by less than about $20\%$ (an estimate, not part of the analysis). Even a $20\%$ reduction would leave $A^{u-d}\simeq0.33$, still about twice the lattice value. Since the isovector momentum fraction is among the best-determined moments of the nucleon, this comparison provides a useful benchmark for future LCSR determinations.

The quark EMT is not conserved by itself, and the pressure integral $\int d^3r\,p^{u+d}=-0.080$~GeV in Table~\ref{tab:sec3} does not vanish. The force density associated with the exchange of momentum between the quark and gluon sectors, which balances this pressure, is derived in the next subsection.
	
\subsection{Quark--gluon force balance}\label{sec:force}
The non-conservation of the quark EMT is associated with the exchange of momentum between the quark and gluon sectors. For a subsystem subject to an external force density $\bm f$, the static momentum-balance equation is $\partial_iT_{ik}=f_k$~\cite{Polyakov:2018exb,Lorce:2021xku}, where $\partial_i$ denotes the ordinary three-dimensional spatial derivative and $i,k$ are spatial indices. Thus, the divergence of the quark stress tensor determines the force density exerted by the gluons on the quarks. From Eq.~\eqref{eq:div} with $\kappa=1$, this force density for a quark channel $j$ is
\begin{align}
	\bm f^{\,j}(\bm r)=-m\,\bm\nabla\widetilde{\bar c}^{\,j}(r)=f^{\,j}_r(r)\,\hat{\bm r},
	\qquad
	f^{\,j}_r(r)=-m\,\frac{d\widetilde{\bar c}^{\,j}(r)}{dr}.
	\label{eq:force}
\end{align}
It is purely radial because $\widetilde{\bar c}^{\,j}$ depends only on $r$, and positive values of $f^{\,j}_r$ point outward. Its radial moment follows from integration by parts, where the boundary term vanishes, and from $\int d^3r\,\widetilde{\bar c}^{\,j}(r)=\bar c^{\,j}(0)$:
\begin{align}
	\int d^3r\,\bm r\cdot\bm f^{\,j}(\bm r)=-m\int d^3r\,\bm r\cdot\bm\nabla\widetilde{\bar c}^{\,j}=3m\,\bar c^{\,j}(0).
	\label{eq:force_moment}
\end{align}
The same result follows from the virial relation~\cite{Laue:1911lrk,Polyakov:2002yz,Polyakov:2018zvc,Lorce:2017xzd}.
Multiplying $\partial_iT^{\,j}_{ik}=f^{\,j}_k$ by $r_k$ and integrating by parts gives
\begin{align}
	\int d^3r\,\bm r\cdot\bm f^{\,j}=-\int d^3r\,T^{\,j}_{kk}=-3\int d^3r\,p^{\,j}(r)=3m\,\bar c^{\,j}(0),
\end{align}
where Eq.~\eqref{eq:integrals} was used. Thus, $\bar c^{\,j}$ determines both the integrated pressure of the quark subsystem and the radial moment of the force exerted on it by the gluons. The force density~\eqref{eq:force} gives a local description of this quark--gluon force balance~\cite{Polyakov:2018exb,Polyakov:2018zvc,Lorce:2021xku}. The relation~\eqref{eq:force_moment} is a global condition. It does not imply that the forces balance at every point.

\begin{figure}[H]
	\centering\includegraphics[width=0.6\textwidth]{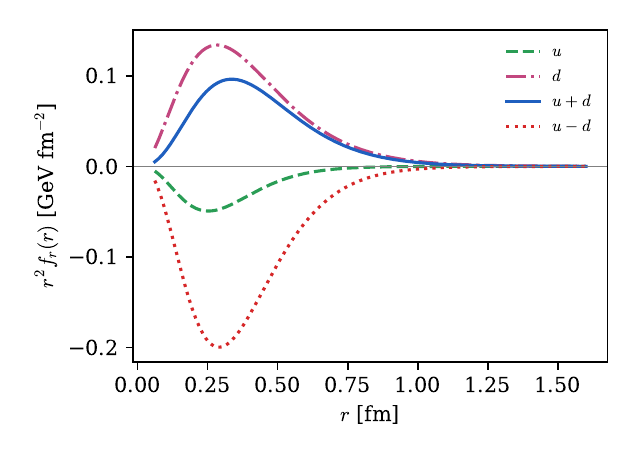}
	\caption{Radial force density $f_r(r)$ exerted by the gluons on the quarks, multiplied by $r^2$. The force density is defined in Eq.~\eqref{eq:force}, and positive values correspond to an outward force.}
	\label{fig:force}
\end{figure}

Figure~\ref{fig:force} shows the radial force density weighted by $r^2$. For the isoscalar channel $u+d$ the radial moment is positive,
\begin{align}
	\int d^3r\,\bm r\cdot\bm f^{\,u+d}=3m\,\bar c^{\,u+d}(0)=3\times0.94\times0.085\simeq+0.240~\mathrm{GeV},
\end{align}
which indicates an overall outward force exerted by the gluons on the quarks. The function $r^2f^{\,u+d}_r$ reaches its maximum at $r\simeq0.34$~fm. This outward force compensates the net negative pressure of the quark subsystem, $\int d^3r\,p^{\,u+d}=-0.080$~GeV, in the global sense of the virial relation. For the single flavors the radial moments are $+0.307$~GeV for the $d$ quark and $-0.068$~GeV for the $u$ quark. The gluon force is therefore outward for the $d$ quark and slightly inward for the $u$ quark, and the extrema of $r^2f^{\,j}_r$ occur at approximately $0.29$ and $0.25$~fm, respectively.

The isovector combination has the radial moment $-0.375$~GeV, which is the difference of the $u$ and $d$ values, $-0.068-0.307$. This large value reflects the substantial difference between the forces acting on the $u$ and $d$ quarks. It corresponds to the isovector pressure integral $\int d^3r\,p^{\,u-d}=-m\bar c^{\,u-d}(0)=+0.125$~GeV, i.e.\ to the pronounced violation of the von Laue condition by the isovector pressure shown in Fig.~3 of Ref.~\cite{Dehghan:2025ncw}. Note that the force density is determined by $\bar c^{\,j}$ and inherits the renormalization-scale and scheme dependence of this form factor~\cite{Hatta:2018sqd,Tanaka:2018nae}. If the total EMT is conserved, the force exerted by the quarks on the gluons is $-\bm f^{\,q}$ at every point, which requires $\bar c^{\,q}(t)=-\bar c^{\,g}(t)$ for all $t$. A local test of this Newton's-third-law balance therefore requires the gluon form factor $\bar c^{\,g}(t)$, which is not part of the present quark sector analysis.

\subsection{Mass and mechanical radii}\label{sec:radii}
The mass and mechanical radii can be expressed in closed form in terms of the GFFs and their integrals. The mass radius of a quark channel $j$ is defined from the energy density~\cite{Polyakov:2018zvc,Dumitru:2025gzc},
\begin{equation}
	\langle r^2\rangle_{\rm mass}=\frac{\int d^3r\,r^2\,\varepsilon(r)}{\int d^3r\,\varepsilon(r)}.
\end{equation}
Since $r^2e^{-i\bm\Delta\cdot\bm r}=-\nabla_\Delta^2e^{-i\bm\Delta\cdot\bm r}$ and $f(-\bm\Delta^2)=f(0)-f'(0)\,\bm\Delta^2+\dots$ with $\nabla^2_\Delta\bm\Delta^2=6$, one has
\begin{equation}
	\int d^3r\,r^2\,\widetilde f(r)=6f'(0),
	\label{eq:r2f}
\end{equation}
where the prime denotes differentiation with respect to $t$. Applying this to $\varepsilon(t)=m(A+\kappa\bar c)-\frac{t}{4m}(A-2J+D)$ gives $\varepsilon'(0)=m(A'+\kappa\bar c')-\frac{1}{4m}(A-2J+D)$, all evaluated at $t=0$, and $\varepsilon(0)=m(A+\kappa\bar c)$.

The mechanical radius is defined from the $c$-independent part of the normal force, $p_r^{(D)}(r)=\widetilde D'(r)/(2mr)$, as in Refs.~\cite{Polyakov:2018zvc,Burkert:2018bqq,Burkert:2023atx,Dehghan:2025ncw}. Its integrals are
\begin{equation}
	\int d^3r\,p_r^{(D)}(r)=-\frac{1}{4m}\int_{-\infty}^0D(t)\,dt,
	\qquad
	\int d^3r\,r^2p_r^{(D)}(r)=-\frac{3}{2m}D(0),
\end{equation}
as derived in Appendix~\ref{app:Breit}. The two radii therefore take the closed forms
\begin{equation}
	\begin{aligned}
		\langle r^2\rangle_{\rm mass}
		&=\frac{6\Big[A'(0)+\kappa\bar c'(0)-\dfrac{A(0)-2J(0)+D(0)}{4m^2}\Big]}{A(0)+\kappa\bar c(0)},
		\\[2mm]
		\langle r^2\rangle_{\rm mech}
		&=\frac{6D(0)}{\displaystyle\int_{-\infty}^0D(t)\,dt}=6\,g_p^D\big(p^D-1\big).
	\end{aligned}
	\label{eq:radii}
\end{equation}
In the last equality the $p$-pole parametrization $G(t)=G(0)/(1-g_pt)^p$ was used, for which $G'(0)=G(0)\,g_p\,p$ and $\int_{-\infty}^0G\,dt=G(0)/[g_p(p-1)]$ for $p>1$. The mechanical radius does not depend on $\kappa$ or on $\bar c$. The mass radius refers to the energy distribution of the quark channel, normalized to its own energy $m[A(0)+\kappa\bar c(0)]$ and not to the proton mass.

For $\kappa=1$ the mass radii are $0.685$, $0.731$, $0.700$ and $0.643$~fm, and the mechanical radii are $0.616$, $0.639$, $0.630$ and $0.457$~fm for the $u$, $d$, $u+d$ and $u-d$ channels, respectively. These values agree with Table~IV of Ref.~\cite{Dehghan:2025ncw} within the rounding accuracy of the fit parameters. The closed form of the mechanical radius shows that it is fixed by the slope parameter $g_p^D$ and the power $p^D$ of the $D$-term fit. Since $\int_{-\infty}^0D\,dt$ runs over all $t$, the radius depends on the $p$-pole form over the whole range. 


For comparison, the proton charge radius is $0.831$~fm~\cite{Xiong:2019umf}. An analysis of $J/\psi$ photoproduction gives a mass radius of about $0.55$~fm~\cite{Kharzeev:2021qkd}. That value is defined from the gluonic form factors and is therefore only indicative for the quark channels considered here. Other determinations of the proton mass and mechanical radii are discussed in Refs.~\cite{Dehghan:2025ncw,Burkert:2023wzr}.

\section{Flavor dependence of the DVCS subtraction constant}\label{sec:dvcs}
In DVCS, the $D$-term contributes to the subtraction constant of the Compton form factor. This subtraction constant is a charge-weighted sum over the quark flavors of the Gegenbauer coefficients of the $D$-term, and it is the quantity that DVCS data constrain~\cite{Burkert:2018bqq,Kumericki:2019ddg,Dutrieux:2021nlz}. Extracting the isoscalar $D$-term $D^{u+d}$ from it therefore requires an assumption on the flavor structure of the underlying GPDs, and the commonly adopted assumption $D^u=D^d$ can bias the result. In this section, we establish the relations between the quark $D$-terms and the subtraction constant, and we use the LCSR results to quantify the effect of the flavor-symmetry assumption.

The relations of this section hold at leading order in $\alpha_s$ and leading twist~\cite{Belitsky:2001ns,Kumericki:2007sa}. Only the valence flavors $u$ and $d$ enter the charge-weighted sum. The gluon $D$-term enters the subtraction constant only at next-to-leading order and is not included. QCD evolution from the input scale $\mu=1$~GeV to the DVCS scale is neglected. A further truncation, in the number of Gegenbauer coefficients, is introduced in Sec.~\ref{sec:dvcs2} where it is used.

\subsection{GPD moments and the DVCS subtraction constant}\label{sec:dvcs1}
The connection between the quark GFFs and the subtraction constant follows from the second Mellin moments of the GPDs $H^q(x,\xi,t)$ and $E^q(x,\xi,t)$~\cite{Ji:1996nm,Diehl:2003ny,Goeke:2001tz}, where $x$ is the average longitudinal momentum fraction and $\xi=-\Delta^+/(2P^+)$ is the skewness, defined with the light-cone components $a^+$ of four-vectors. These moments are the matrix elements of the quark EMT component $T_q^{++}$~\cite{Ji:1996ek,Ji:1996nm,Diehl:2003ny,Goeke:2001tz},
\begin{equation}
	\langle p'|T_q^{++}|p\rangle=P^+\int_{-1}^1dx\,x\Big[H^q\,\bar u'\gamma^+u+E^q\,\bar u'\frac{i\sigma^{+\rho}\Delta_\rho}{2m}u\Big].
\end{equation}
Since $g^{++}=0$, the $\bar c^q$ term of Eq.~\eqref{eq:param} does not contribute to this component. For $\mu=\nu=+$, with $\Delta^+=-2\xi P^+$ and $X\equiv\bar u'\,i\sigma^{+\rho}\Delta_\rho u/(2m)$, the remaining terms of Eq.~\eqref{eq:param} are
\begin{equation}
	A^q\frac{(P^+)^2}{m}\bar u'u,\qquad 2J^q\,P^+X,\qquad D^q\,\xi^2\frac{(P^+)^2}{m}\bar u'u .
\end{equation}
The Gordon identity gives $P^+\bar u'u/m=\bar u'\gamma^+u-X$, so that
\begin{equation}
	\langle p'|T_q^{++}|p\rangle=P^+\Big[\big(A^q+\xi^2D^q\big)\bar u'\gamma^+u+\big(2J^q-A^q-\xi^2D^q\big)X\Big].
\end{equation}
Comparing with the GPD expression and using $B^q=2J^q-A^q$ gives the polynomiality relations\cite{Ji:1998pc,Goeke:2001tz,Diehl:2003ny}
\begin{equation}
	\int_{-1}^1dx\,x\,H^q(x,\xi,t)=A^q(t)+\xi^2D^q(t),
	\qquad
	\int_{-1}^1dx\,x\,E^q(x,\xi,t)=B^q(t)-\xi^2D^q(t).
	\label{eq:polynomiality}
\end{equation}
The coefficients of $\xi^2$ are determined entirely by the $D$-term.

In the GPDs, the $D$-term contributes with opposite signs to $H^q$ and $E^q$~\cite{Polyakov:1999gs},
\begin{equation}
	H^q(x,\xi,t)\big|_D=\theta(\xi-|x|)\,\mathcal D^q(x/\xi,t),
	\qquad
	E^q(x,\xi,t)\big|_D=-\theta(\xi-|x|)\,\mathcal D^q(x/\xi,t),
\end{equation}
where the function $\mathcal D^q(z,t)$ is expanded in Gegenbauer polynomials,
\begin{equation}
	\mathcal D^q(z,t)=(1-z^2)\sum_{n\ \mathrm{odd}}d_n^q(t)\,C_n^{3/2}(z).
\end{equation}
Inserting $H^q|_D$ into Eq.~\eqref{eq:polynomiality} and substituting $x=\xi z$ gives $\int dx\,x\,H^q|_D=\xi^2\int_{-1}^1dz\,z\,\mathcal D^q(z,t)$, so that the $D$-term form factor is the first moment of $\mathcal D^q$:
\begin{equation}
	D^q(t)=\int_{-1}^1dz\,z\,\mathcal D^q(z,t)=\frac45\,d_1^q(t).
	\label{eq:D_d1}
\end{equation}
The last equality follows from $z=C_1^{3/2}(z)/3$ and the orthogonality of the Gegenbauer polynomials with weight $1-z^2$, with $\int_{-1}^1dz\,(1-z^2)\big[C_1^{3/2}\big]^2=12/5$.

At leading order, the Compton form factor $\mathcal H$ obeys a once-subtracted dispersion relation at fixed $t$~\cite{Anikin:2007yh,Kumericki:2007sa,Pasquini:2014vua}. The subtraction constant is the contribution of the $D$-term and reads~\cite{Polyakov:2018zvc,Pasquini:2014vua}
\begin{equation}
	\Delta(t)=2\sum_qe_q^2\int_{-1}^1dz\,\frac{\mathcal D^q(z,t)}{1-z}=4\sum_qe_q^2\sum_{n\ \mathrm{odd}}d_n^q(t).
	\label{eq:Delta}
\end{equation}
For the second equality, $(1-z^2)/(1-z)=1+z$ and $C_n^{3/2}=P'_{n+1}$ (the derivative of the Legendre polynomial), so that for odd $n$
\begin{equation}
	\int_{-1}^1dz\,(1+z)\,C_n^{3/2}(z)=\int_{-1}^1dz\,P'_{n+1}(z)+\int_{-1}^1dz\,z\,P'_{n+1}(z)=0+2=2.
\end{equation}
Here $\int P'_{n+1}\,dz=P_{n+1}(1)-P_{n+1}(-1)=0$, since $n+1$ is even, and $\int zP'_{n+1}\,dz=[zP_{n+1}]_{-1}^1-\int P_{n+1}\,dz=2$. The overall signs of $\mathcal H$ and $\Delta$ depend on the conventions of the dispersion relation. We follow Ref.~\cite{Pasquini:2014vua}. The relation~\eqref{eq:Delta} is exact at leading order. Connecting $\Delta$ to $D^q$ requires a truncation of the sum over $n$, which is made in the next subsection.

\subsection{Flavor-symmetry bias in the isoscalar $D$-term}\label{sec:dvcs2}
The sum over Gegenbauer coefficients in Eq.~\eqref{eq:Delta} is truncated to its first term, $\sum_{n\ \mathrm{odd}}d_n^q\simeq d_1^q$. The higher coefficients $d_n^q$ with $n\geq3$ are not related to the $D$-term form factor and are neglected. With $d_1^q=\frac54D^q$ from Eq.~\eqref{eq:D_d1}, and with the charges $e_u^2=4/9$ and $e_d^2=1/9$, Eq.~\eqref{eq:Delta} gives
\begin{align}
	\Delta(t)\simeq4\sum_{q=u,d}e_q^2\,\frac54D^q(t)=5\sum_{q=u,d}e_q^2D^q(t)=\frac59\big[4D^u(t)+D^d(t)\big].
\end{align}
Expressing $D^u=\frac12(D^{u+d}+D^{u-d})$ and $D^d=\frac12(D^{u+d}-D^{u-d})$ yields
\begin{align}
	\Delta(t)\simeq\frac{25}{18}D^{u+d}(t)+\frac56D^{u-d}(t).
	\label{eq:Delta-approx}
\end{align}
As stated at the beginning of this section, the sum over flavors is restricted to the valence quarks $u$ and $d$, and QCD evolution from $\mu=1$~GeV is not included.

DVCS measurements constrain $\Delta(t)$ and not the individual flavor contributions to the $D$-term. Extracting the isoscalar form factor $D^{u+d}(t)$ therefore requires an assumption about the flavor structure~\cite{Shanahan:2018nnv,Kumericki:2019ddg, Dutrieux:2021nlz,Burkert:2023wzr}. A commonly used relation is $D^{u+d}=\frac{18}{25}\Delta$~\cite{Polyakov:2018zvc}, which follows from the approximation $D^u(t)=D^d(t)$, or equivalently $D^{u-d}(t)=0$. This assumption is motivated by the large-$N_c$ limit, in which the flavor-singlet combination
$D^u+D^d\sim N_c^2$ dominates over the isovector combination
$D^u-D^d\sim N_c$~\cite{Goeke:2001tz}. Under this assumption,
Eq.~\eqref{eq:Delta-approx} reduces to $\Delta_{\rm sym}(t)=\frac{25}{18}D^{u+d}(t)$. An extraction based on this relation from the measured $\Delta$ gives
$D^{u+d}_{\rm extr}=\frac{18}{25}\Delta=\mathcal R(t)D^{u+d}(t)$, where
\begin{align}
	\mathcal R(t)\equiv\frac{\Delta(t)}{\Delta_{\rm sym}(t)}=1+\frac35\,\frac{D^{u-d}(t)}{D^{u+d}(t)}=\frac{4D^u(t)+D^d(t)}{\frac52\big[D^u(t)+D^d(t)\big]}.
	\label{eq:R}
\end{align}
The second equality follows from $\frac56\big/\frac{25}{18}=\frac35$, and the last from inserting the single-flavor combinations. Thus $\mathcal R$ is the factor by which the flavor-symmetric extraction overestimates $|D^{u+d}|$ when $\mathcal R>1$. For the present LCSR results $\mathcal R(t)>1$ throughout the range considered.

\begin{figure}[H]
	\centering
	\includegraphics[width=\textwidth]{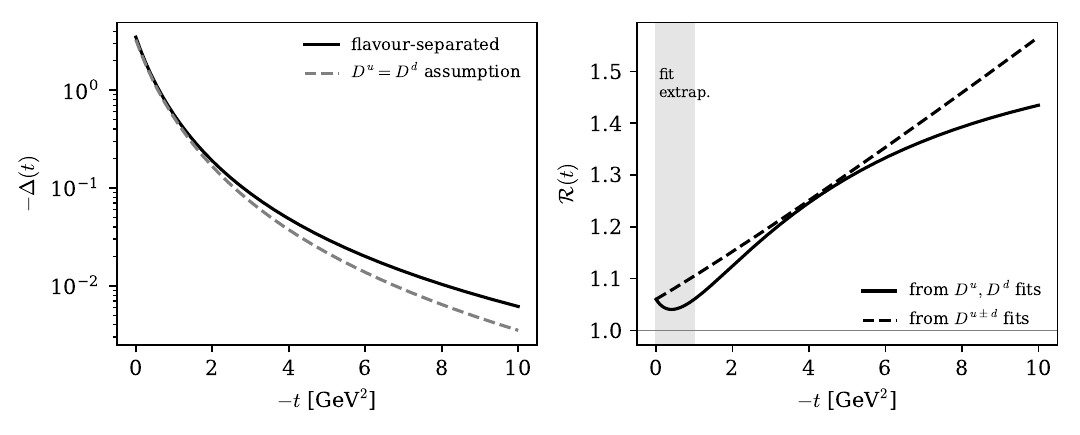}
		\caption{Left: $-\Delta(t)$ obtained from Eq.~\eqref{eq:Delta-approx}, compared with the flavor-symmetric result. Right: flavor-bias factor $\mathcal R(t)$ obtained from the separate $D^u,D^d$ fits (solid) and from the $D^{u\pm d}$ fits (dashed). The shaded region, $-t<1$~GeV$^2$, is reached by $p$-pole fit as discussed.}
	\label{fig:dvcs}
\end{figure}

The numerical results are given in Table~\ref{tab:dvcs} and Fig.~\ref{fig:dvcs}.  At $t=0$ the bias is about $6\%$, reflecting the similar magnitudes of $D^u(0)$ and $D^d(0)$. This is consistent with the large-$N_c$ expectation $D^u\simeq D^d$~\cite{Polyakov:2018zvc}. For the single-flavor fits, $\mathcal R$ first decreases slightly to $1.041$ at $-t=0.5~\mathrm{GeV}^2$ and then increases, reaching about $25\%$ at $-t=4~\mathrm{GeV}^2$ and $44$--$57\%$ at $-t=10~\mathrm{GeV}^2$ for the two sets of fits. The increase at large $-t$ is associated with the faster falloff of $D^d(t)$ compared with $D^u(t)$, as reflected in the $p$-pole powers $p^{D^d}=4.19$ and $p^{D^u}=2.52$. For the single-flavor fits this gives the asymptotic limit $\mathcal R\to4/(5/2)=1.6$, because $D^d$ becomes negligible compared with $D^u$. Consequently, the flavor-symmetric assumption becomes increasingly inadequate at larger momentum transfers.

The flavor dependence of the $D$-term also affects the pressure profile. Imposing $D^u=D^d$ changes the normalization of the extracted isoscalar $D$-term by the factor $\mathcal R(0)\simeq1.06$, and it changes its $t$-dependence, because $\mathcal R$ varies with $t$. Both effects modify the resulting pressure distribution.

The two rows of $\mathcal R(t)$ in Table~\ref{tab:dvcs} differ because the four channels $u$, $d$, $u+d$ and $u-d$ were fitted independently, so the fitted isoscalar and isovector form factors do not exactly coincide with the sum and difference of the single-flavor fits at $t\neq0$. For example, at $-t=1~\mathrm{GeV}^2$,
\begin{align}
	D^{u-d}&=\frac{-0.236}{(1+0.892)^{2.003}}\simeq-0.066,\nonumber\\
	D^u-D^d&=\frac{-1.300}{(1+1.067)^{2.520}}-\frac{-1.064}{(1+0.548)^{4.188}}\simeq-0.209+0.170=-0.038.
\end{align}
The isovector fit has a power $p^{D^{u-d}}=2.003$ much smaller than $p^{D^{u+d}}=3.101$, so that $D^{u-d}/D^{u+d}$ keeps growing with $-t$. By our estimate it reaches $1$ near $-t\simeq10.6~\mathrm{GeV}^2$, just beyond the window, where $D^d=\frac12(D^{u+d}-D^{u-d})$ would change sign. The $u\pm d$ fits therefore do not have the bound $\mathcal R\leq1.6$ of the single-flavor fits. A simultaneous fit of the $u$ and $d$ channels, followed by constructing their sum and difference, would ensure consistency and remove this fitting ambiguity.

Finally, a quantitative comparison with DVCS data from JLab requires evolving the input form factors from $\mu=1$~GeV to the experimental scale. Under QCD evolution the quark and gluon $D$-terms mix, so the evolution of the quark contribution cannot be treated independently of the gluon contribution~\cite{Kumericki:2007sa,Polyakov:2018zvc,Goeke:2001tz}.

\begin{table}[H]
	\centering
	\renewcommand{\arraystretch}{1.3}
	\setlength{\tabcolsep}{14pt}
		\caption{DVCS subtraction constant $\Delta(t)$ (dimensionless) and flavor-bias factor $\mathcal R(t)$ at leading order and leading twist, with the $p$-pole forms used at all $t$. The two determinations of $\mathcal R(t)$ use either the separately fitted $D^u$ and $D^d$ form factors or the independently fitted $D^{u+d}$ and $D^{u-d}$ form factors. Their difference reflects the independent fits of the four channels. }
	\label{tab:dvcs}
	\begin{tabular}{lrrrrrrr}
		\hline\hline
		$-t$ [GeV$^2$] & 0 & 0.5 & 1 & 2 & 4 & 6 & 10\\
		\hline
		$\Delta(t)$
		& $-3.48$ & $-1.20$ & $-0.558$ & $-0.189$
		& $-0.0484$ & $-0.0199$ & $-0.00615$\\[3pt]
		$\mathcal R(t)$, from $D^u,D^d$ fits
		& 1.060 & 1.041 & 1.060 & 1.124
		& 1.247 & 1.333 & 1.435\\[3pt]
		$\mathcal R(t)$, from $D^{u\pm d}$ fits
		& 1.060 & 1.082 & 1.105 & 1.152
		& 1.251 & 1.354 & 1.566\\[3pt]
		\hline\hline
	\end{tabular}
\end{table}

\section{Hawking--Ellis classification and energy conditions}\label{sec:ec}
The Hawking--Ellis classification characterizes the algebraic structure of the EMT and determines whether it admits a physically meaningful local rest frame. It is closely connected to the energy conditions, which constrain the energy density and the principal pressures measured by physical observers. In this section, we examine the Hawking--Ellis type and the null, weak, strong and dominant energy conditions of the quark EMT. The energy conditions are evaluated on the equatorial plane of a proton polarized along $\hat z$, where the energy flux is largest~\cite{Dumitru:2025gzc}. The energy-condition theorems of general relativity are formulated for the total EMT~\cite{Hawking:1973uf}. Their application to the quark contribution alone is therefore not a strict requirement, but a diagnostic of whether this subsystem admits an interpretation in terms of an effective medium. We pay particular attention to the dependence of these properties on the non-conserved $\bar c$ term and on the spatial resolution of the LCSR input, and we compare with the classification obtained from lattice determinations of the total EMT.

\subsection{Eigenvalue problem and energy conditions}\label{sec:eigen}
In an orthonormal frame on the equatorial plane, the static quark EMT has the nonzero components $T^{\hat t\hat t}=\varepsilon$, $T^{\hat r\hat r}=p_r$ and $T^{\hat\theta\hat\theta}=T^{\hat\phi\hat\phi}=p_t$. For a proton polarized along $\hat z$, the energy flux in Eq.~\eqref{eq:flux} gives an off-diagonal component $T^{\hat t\hat\phi}=M$ with $4M^2=\widetilde J'(r)^2$. The nontrivial part of the mixed tensor $T^a{}_b$ is its $t$--$\phi$ block,
\begin{align}
	T^a{}_b=\begin{pmatrix}\varepsilon&-M\\ M&-p_t\end{pmatrix},
	\qquad
	\det(T^a{}_b-\lambda I)=\lambda^2-(\varepsilon-p_t)\lambda-\varepsilon p_t+M^2=0,
\end{align}
whose eigenvalues are
\begin{align}
	\lambda_\pm=\frac12\Big[\varepsilon-p_t\pm\sqrt\Gamma\Big],
	\qquad
	\Gamma(r)=(\varepsilon+p_t)^2-4M^2=(\varepsilon+p_t)^2-\widetilde J'(r)^2 .
\end{align}
With the expressions of Sec.~\ref{sec:static}, the combination $\varepsilon+p_t$ is
\begin{equation}
	\varepsilon+p_t=m\widetilde A-\frac{1}{4m}\big[t(A-2J)\big]_{\rm FT}-\frac{\widetilde D'(r)}{4mr}.
	\label{eq:Gamma}
\end{equation}
Here the $\bar c$ terms cancel, and the $D$ terms combine because $\widetilde D''=[tD]_{\rm FT}-2\widetilde D'/r$.

For $\Gamma>0$ the eigenvalues are real. Since $(\varepsilon-\lambda_+)(\varepsilon-\lambda_-)=M^2$, exactly one of the two eigenvectors is timelike, and the tensor is of Hawking--Ellis type~I. If $\varepsilon+p_t>0$, the timelike eigenvalue is $\lambda_+$, and the rest-frame energy density and the principal pressures are
\begin{align}
	\rho=\frac12(\varepsilon-p_t)+\frac12\sqrt\Gamma,
	\qquad
	P_1=\frac12(p_t-\varepsilon)+\frac12\sqrt\Gamma,
	\qquad P_2=p_t,\qquad P_3=p_r,
\end{align}
so that
\begin{align}
	\rho+P_1=\sqrt\Gamma,\qquad
	\rho+P_2=\frac12\big(\varepsilon+p_t+\sqrt\Gamma\big),\qquad
	\rho+P_3=\frac12\big(\varepsilon-p_t+\sqrt\Gamma\big)+p_r .
\end{align}
If instead $\varepsilon+p_t<0$, the timelike eigenvalue is $\lambda_-$, one finds $\rho+P_1=-\sqrt\Gamma<0$, and the NEC is violated although the tensor is of type~I. For $\Gamma<0$ the two eigenvalues form a complex-conjugate pair, and the tensor is of type~IV. It has no causal eigenvector and violates all the standard energy conditions~\cite{Hawking:1973uf,Dumitru:2025gzc}. The boundary $\Gamma=0$ separates the two regions and is generically associated with type~II for $M\neq0$.

For a type-I tensor, the energy conditions are inequalities for $\rho$ and $P_i$. The null energy condition  requires $\rho+P_i\geq0$ for $i=1,2,3$. The weak energy condition (WEC) requires, in addition, $\rho\geq0$. The strong energy condition (SEC) requires $\rho+P_i\geq0$ and $\rho+P_1+P_2+P_3\geq0$. The dominant energy condition (DEC) requires $\rho\geq|P_i|$ for all $i$~\cite{Hawking:1973uf,Lorce:2018egm,Dumitru:2025gzc}. For $\varepsilon+p_t>0$, the conditions $\rho+P_1\geq0$ and $\rho+P_2\geq0$ hold automatically, so the NEC reduces to $\rho+p_r\geq0$.

\paragraph*{Role of $\bar c$.}
The non-conserved term adds $\kappa m\widetilde{\bar c}\,\delta^a{}_b$ to the mixed tensor $T^a{}_b$. Since it is proportional to the identity, it shifts all eigenvalues by the same amount without changing the eigenvectors. In terms of the rest-frame quantities,
\begin{align}
	\rho\to\rho+\kappa m\widetilde{\bar c},\qquad P_i\to P_i-\kappa m\widetilde{\bar c}.
\end{align}
It follows that $\Gamma$, the Hawking--Ellis type and all combinations $\rho+P_i$ are independent of $\bar c$. The type and the NEC of the quark EMT are therefore determined by $A$, $J$ and $D$ alone, while the WEC, SEC and DEC depend on $\bar c$ through $\rho$ and $P_i$. This is the same mechanism by which a term proportional to the metric, such as a cosmological constant, drops out of the NEC.

\paragraph*{Averaged null energy condition.}
The averaged null energy condition (ANEC) applied to the Breit-frame EMT~\cite{Dumitru:2025gzc} requires $\int_{-\infty}^0dt\,\big[mA-\frac{t}{4m}(A-2J)\big]\geq0$. It is also independent of $\bar c$, since $k^\mu k^\nu g_{\mu\nu}=0$ for a null vector $k^\mu$. For the $p$-pole fits, with $p>2$,
\begin{align}
	\mathcal A^j&\equiv\int_{-\infty}^0dt\Big[mA^j(t)-\frac{t}{4m}\big(A^j(t)-2J^j(t)\big)\Big]\nonumber\\
	&=\frac{mA^j_0}{g^j_A(p^j_A-1)}+\frac{1}{4m}\Big[\frac{A^j_0}{(g^j_A)^2(p^j_A-1)(p^j_A-2)}-\frac{2J^j_0}{(g^j_J)^2(p^j_J-1)(p^j_J-2)}\Big]\geq0,
	\label{eq:anec}
\end{align}
where $A^j_0=A^j(0)$, $J^j_0=J^j(0)$ and $g^j_{A,J}$, $p^j_{A,J}$ are the fit parameters. We obtain $\mathcal A=0.666$, $0.101$, $0.759$ and $0.570$~GeV$^3$ for the $u$, $d$, $u+d$ and $u-d$ channels, respectively. All values are positive, so the ANEC is satisfied in every channel. 

\subsection{Central behavior of the densities}\label{sec:center}
The spatial resolution of the input was discussed in Sec.~\ref{sec:input}. The distances below $r_{\min}\simeq0.062$~fm, which corresponds to $-t>10~\mathrm{GeV}^2$ play good roles. This is particularly important at the center of the proton. The central values $\varepsilon(0)$ and $p(0)$ require the convergence of
\begin{align}
	\int_0^\infty dk\,k^4D(-k^2),
\end{align}
which holds for a $p$-pole only if $p^D>5/2$. The fit of $D^u$ has $p^{D^u}=2.52$, only marginally above this threshold, and for the isovector form factor $p^{D^{u-d}}=2.003$, so that the integral diverges. The central values are therefore either highly sensitive to the assumed large-$|t|$ behavior or divergent within the adopted parametrization. We restrict the analysis to $r\geq r_{\min}$ and do not quote values at $r=0$.

The divergence is a consequence of extending the $p$-pole fits beyond the range in which they were obtained. Perturbative QCD predicts $D(t)\sim1/t^3$ at large $-t$~\cite{Tong:2022zax}, which makes the integral convergent and would give finite central densities. Their numerical values would, however, depend on how the asymptotic behavior is matched to the form factors in the LCSR region.

\subsection{Results for the quark EMT}\label{sec:ec_results}
\begin{figure}[H]
	\centering\includegraphics[width=0.95\textwidth]{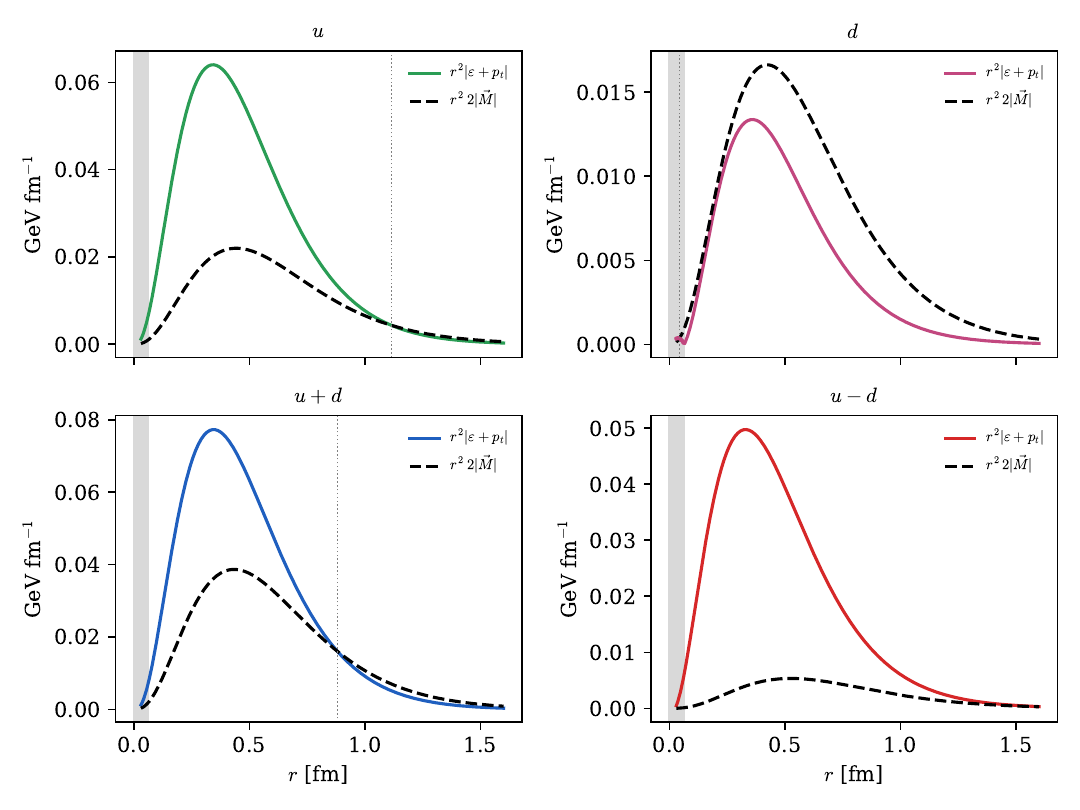}
		\caption{Radial profiles of $r^2|\varepsilon+p_t|$ (solid) and $2r^2|\bm M|$ (dashed) on the equatorial plane. The tensor is of type~IV wherever the dashed curve exceeds the solid one, corresponding to $\Gamma<0$. Dotted vertical lines indicate the transition radii $R_\Gamma$, and the gray band marks the unresolved region $r<r_{\min}$.}
	\label{fig:gamma}
\end{figure}

\begin{figure}[H]
	\centering\includegraphics[width=\textwidth]{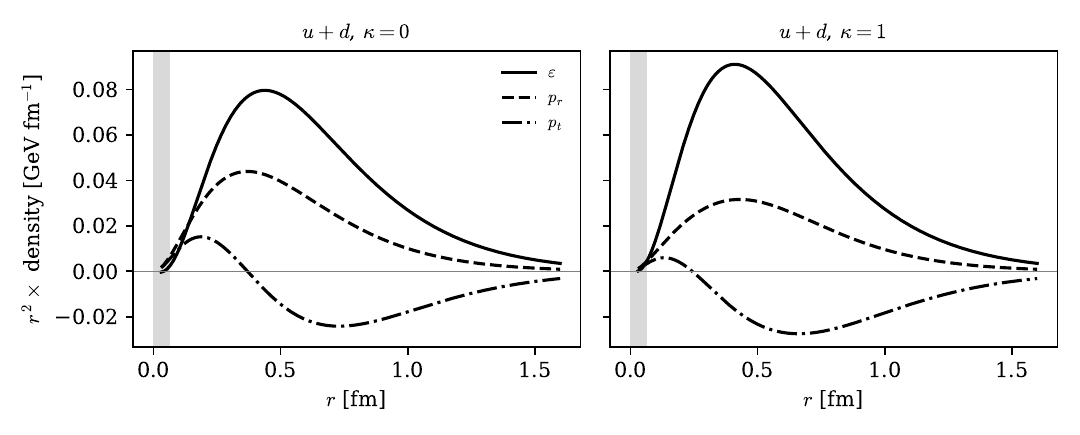}
		\caption{Radial profiles of the energy density $r^2\varepsilon$, the radial pressure $r^2p_r$ and the tangential pressure $r^2p_t$ for the isoscalar quark EMT with $\kappa=0$ (left) and $\kappa=1$ (right).}
	\label{fig:dens}
\end{figure}

The numerical results are summarized in Table~\ref{tab:ec} and Figs.~\ref{fig:gamma} and~\ref{fig:dens}. For the isoscalar quark tensor, the region $r_{\min}\leq r<R_\Gamma$, with $R_\Gamma=0.88$~fm, is of type~I and satisfies the NEC and the WEC. The SEC holds up to $0.849$~fm for $\kappa=0$ and up to $0.825$~fm for $\kappa=1$. The shift of the SEC boundary with $\kappa$ follows from $\rho+\sum_iP_i\to\rho+\sum_iP_i-2\kappa m\widetilde{\bar c}$, so that a positive $\bar c^{u+d}$ makes the SEC more restrictive. The DEC also depends on $\kappa$. For $\kappa=0$ it is violated for $r<0.145$~fm, where the radial pressure exceeds the energy density. Including $\bar c$ reduces this region to $r<0.067$~fm. This is consistent with the positive value of $\bar c^{u+d}$, which increases the energy density and decreases the principal pressures. For $\kappa=1$ the DEC is therefore violated only in a thin layer, $0.062\leq r<0.067$~fm, at the lower edge of the resolved region. For $r>R_\Gamma$ the energy flux becomes large enough to make $\Gamma$ negative, and the tensor changes to type~IV. The energy density and the pressures are small in this outer region. Since $R_\Gamma$ lies well above $\hbar c/(1~\mathrm{GeV})\simeq0.2$~fm, the location of the type-I/type-IV boundary is controlled by the extrapolation of the $p$-pole fits to $-t<1~\mathrm{GeV}^2$ (Sec.~\ref{sec:input}).

The single-flavor channels show a different pattern. The $d$-quark tensor is of type~IV throughout the resolved region, since its $R_\Gamma=0.043$~fm lies below $r_{\min}$. As seen in Fig.~\ref{fig:gamma}, the large value of $J^d(0)$ relative to $A^d(0)$ leads to an energy flux that exceeds $|\varepsilon^d+p_t^d|$ throughout this region, so none of the four energy conditions is satisfied. The $u$-quark tensor, in contrast, is of type~I up to $R_\Gamma=1.115$~fm, satisfies the NEC and the WEC throughout this interval, and satisfies the SEC up to $1.014$~fm. Its DEC-violating core extends from $r_{\min}$ to $0.106$~fm for $\kappa=0$ and to $0.154$~fm for $\kappa=1$. This change is opposite to that of the isoscalar channel, because $\bar c^u(0)$ is negative.

The isovector tensor is of type~I up to $R_\Gamma=1.699$~fm, and its energy conditions are sensitive to $\bar c^{u-d}$. For $\kappa=0$ the NEC and WEC hold throughout the type-I region, the DEC is violated for $r<0.081$~fm, and the SEC holds up to $1.602$~fm. For $\kappa=1$ the WEC is violated for $r<0.077$~fm, because the negative $\bar c^{u-d}$ lowers the energy density, and the DEC is violated up to $r=0.339$~fm. The latter reflects the large magnitude of $\bar c^{u-d}$.

The failure of the DEC means that the radial pressure exceeds the energy density at those distances, so that the corresponding quark matter cannot be described as a subluminal classical medium. Similar behavior has been discussed for the total EMT in connection with the large central pressure~\cite{Burkert:2018bqq,Lorce:2018egm,Dumitru:2025gzc}.

Dumitru and Noronha~\cite{Dumitru:2025gzc} studied the Hawking--Ellis type of the total EMT, using the lattice GFFs of Ref.~\cite{Hackett:2023rif}. Their dipole parametrizations were matched to a $1/t^3$ asymptotic tail. They found a type-IV core surrounded by a type-I exterior, with the transition at a gravitational radius of approximately $1.1$--$2$ reduced Compton wavelengths, i.e.\ $0.23$--$0.42$~fm, depending on the matching point. The isoscalar quark tensor studied here shows the opposite radial ordering: it is of type~I in the inner resolved region and becomes type~IV beyond $R_\Gamma=0.88$~fm.

The two results are not in contradiction, because they refer to different tensors. The total EMT includes quark and gluon contributions and is conserved, whereas the quark EMT alone is not. The gluon contribution obtained from the sum rules (Table~\ref{tab:sec3}) carries about $14\%$ of the proton energy, $0.133/0.94$, but it contributes to the angular momentum and to the $D$-term as well. This share is smaller than the gluon momentum fraction of about $0.5$ found in lattice QCD, which reflects the tension discussed in Sec.~\ref{sec:energy}. The two analyses also rely on different large-$|t|$ behaviors, $p$-pole extrapolations here and a perturbative-QCD tail in the lattice analysis~\cite{Tong:2022zax}. The comparison therefore illustrates the sensitivity of the Hawking--Ellis classification, in particular the location of the transition between types~I and~IV, to the behavior of the GFFs at large and small $|t|$. 

\begin{table}[H]
	\centering
	\renewcommand{\arraystretch}{1.3}
	\setlength{\tabcolsep}{14pt}
		\caption{Radial intervals (in fm) in which the quark EMT is of type~I and satisfies the respective energy conditions, evaluated on the equatorial plane over $0.062\leq r\leq2$~fm with a grid spacing of $0.005$~fm. Intervals of the form $r<x$ start at $r_{\min}=0.062$~fm. $R_\Gamma$ is the radius at which $\Gamma$ vanishes; for the $d$ channel it lies below $r_{\min}$. The Hawking--Ellis type and the NEC are independent of $\kappa$.}
	\label{tab:ec}
	\begin{tabular}{llcccccc}
		\hline\hline
		& $\kappa$ & $R_\Gamma$ [fm] & type I, NEC & WEC & SEC & DEC\\
		\hline
		$u$   & 0 & 1.115 & $r<1.115$ & $r<1.115$ & $r<1.014$ & $0.106<r<1.115$\\[3pt]
		& 1 &       & $r<1.115$ & $r<1.115$ & $r<1.014$ & $0.154<r<1.115$\\[3pt]
		$d$   & 0, 1 & 0.043 & none & none & none & none\\[3pt]
		$u+d$ & 0 & 0.880 & $r<0.880$ & $r<0.880$ & $r<0.849$ & $0.145<r<0.880$\\[3pt]
		& 1 &       & $r<0.880$ & $r<0.880$ & $r<0.825$ & $0.067<r<0.880$\\[3pt]
		$u-d$ & 0 & 1.699 & $r<1.699$ & $r<1.699$ & $r<1.602$ & $0.081<r<1.699$\\[3pt]
		& 1 &       & $r<1.699$ & $0.077<r<1.699$ & $r<1.607$ & $0.339<r<1.699$\\
		\hline\hline
	\end{tabular}
\end{table}

\section{Discussion and conclusions}\label{sec:concl}
The stability discussed in this work refers to the mechanical equilibrium of internal forces, not to the stability of the proton against decay. The latter is governed by baryon-number conservation in the Standard Model and lies outside the scope of the present analysis. The neutron, whose GFFs follow from those of the proton through $u\leftrightarrow d$ in the isospin limit, has the same mechanical properties for the total EMT, although it undergoes weak decay. Within this mechanical interpretation, our results complement the analysis of Ref.~\cite{Dehghan:2025ncw} in the following respects.

Its pressure integral is nonzero, $\int d^3r\,p^{u+d}=-m\bar c^{u+d}(0)=-0.080$~GeV, and its stress tensor has a nonvanishing divergence, $-m\bm\nabla\widetilde{\bar c}^{\,u+d}$, as given in Eq.~\eqref{eq:div}. If the total EMT is conserved, the gluons must exert a compensating force on the quarks. The corresponding force density is outward (Fig.~\ref{fig:force}), concentrated mainly between $0.2$ and $0.5$~fm, with a radial moment of $+0.240$~GeV. This is the mechanical content of the relation $\bar c^q+\bar c^g=0$~\cite{Polyakov:2018zvc,Polyakov:2018exb,Lorce:2021xku}. Verifying it requires the gluon form factor $\bar c^g(t)$, which is not part of the present quark sector analysis.

The criteria established in Ref.~\cite{Dehghan:2025ncw}, $F_\parallel>0$ and $s>0$, refer to the $\kappa=0$ quark tensor. According to Eq.~\eqref{eq:div}, this tensor is conserved, and its $D$-term is negative, $D^{u+d}(0)=-2.36$. As shown in Sec.~\ref{sec:ec}, its Hawking--Ellis type and its NEC are identical to those of the physical quark EMT, since both are independent of $\bar c$. The isoscalar quark tensor is of type~I and satisfies the NEC and WEC over the resolved interval from $r_{\min}\simeq0.062$~fm to $R_\Gamma=0.88$~fm. The SEC holds up to about $0.85$~fm for $\kappa=0$ and $0.83$~fm for $\kappa=1$. The region of the pressure sign change near $0.55$~fm~\cite{Dehghan:2025ncw} and the mechanical radius of about $0.63$~fm lie within this region. Within the limitations of the input, this supports a consistent mechanical interpretation of the isoscalar quark sector at these distances. However, both the pressure node and $R_\Gamma$ lie above $0.2$~fm.

The DEC is more restrictive and is violated in the central region of the isoscalar quark tensor, for $r<0.145$~fm with $\kappa=0$ and for $r<0.067$~fm with $\kappa=1$. In this region the radial pressure exceeds the energy density, so the quark matter cannot be described as an ordinary subluminal medium. Similar behavior has been discussed for the total EMT in connection with the large central pressure~\cite{Burkert:2018bqq,Lorce:2018egm,Dumitru:2025gzc}. These distances lie close to the Compton wavelength of the proton, where the three-dimensional Breit-frame densities have interpretational ambiguities~\cite{Jaffe:2020ebz,Epelbaum:2022fjc,Freese:2021czn,Freese:2022yur}.

The $d$-quark tensor is of type~IV throughout the resolved region. This gives an algebraic characterization of the observation in Ref.~\cite{Dehghan:2025ncw} that radii assigned to individual flavors do not necessarily have a direct physical interpretation. Flavor-separated mechanical quantities are most meaningful as contributions to suitable combinations, in particular the total EMT.

The flavor dependence of the $D$-term is relevant to its extraction from DVCS. Our results indicate that imposing $D^u=D^d$ biases the isoscalar $D$-term by about $6\%$ at $t=0$, increasing to approximately $25\%$ at $-t=4$~GeV$^2$ and to $44$--$57\%$ at $-t=10$~GeV$^2$ (Sec.~\ref{sec:dvcs}). The range at large $-t$ reflects the two fits of the four channels. The flavor structure of the GFFs should therefore be taken into account when the isoscalar $D$-term is extracted from the subtraction constant. In addition, the gluon $D$-term enters the DVCS amplitude at next-to-leading order and was not included here.

\paragraph*{Summary.}
Starting from the flavor-decomposed LCSR gravitational form factors of the proton~\cite{Dehghan:2025ncw}, we derived the trace form factor, the trace and traceless contributions to the quark energy, the subsystem virial relation and the local force density associated with the exchange of momentum between quarks and gluons. We obtained the relation between the quark $D$-terms and the DVCS subtraction constant, and we examined the Hawking--Ellis classification and the energy conditions of the quark EMT. We also derived closed expressions for the mass and mechanical radii and for the ANEC integral. Two of the results do not depend on the numerical input. The Hawking--Ellis type and the NEC of a partial EMT do not depend on its non-conserved form factor $\bar c$, and the mechanical radius of a $p$-pole $D$-term is $r_{\rm mech}=\sqrt{6g_p(p-1)}$.

Numerically, in this leading-order, valence-only calculation, the isoscalar quark channel carries the energy $0.807$~GeV, of which $0.545$~GeV is traceless. This energy is large compared with lattice determinations of the quark momentum fraction, as is the isovector momentum fraction $A^{u-d}(0)=0.412$, which is more than twice the lattice value. This can be attributed to the fact that here only the flavor separated quark  contributions are considered in the energy momentum tensor current.  The net quark pressure, $-0.080$~GeV, requires an outward gluon force with radial moment $0.240$~GeV and a maximum near $0.34$~fm. The flavor-symmetric assumption in DVCS is accurate to about $6\%$ near $t=0$ but deteriorates as $-t$ increases. The isoscalar quark EMT is of type~I from $r_{\min}$ to $R_\Gamma=0.88$~fm, where it satisfies the NEC and WEC, and it changes to type~IV beyond. The DEC is violated in a small central region, and the $d$-quark tensor is of type~IV throughout. The obtained results can help us in further understanding the internal structure and inner dynamics of the proton.


\section*{Declaration of AI-assisted language editing}
The authors have used AI tools, only for language editing and improving the readability of the manuscript. The authors have reviewed and edited the manuscript and take full responsibility for its scientific content.
\appendix
\renewcommand{\thesection}{\Alph{section}}
\renewcommand{\thesubsection}{\thesection. \arabic{subsection}}	
\section{Breit-frame matrix elements}\label{app:Breit}
In the Breit frame the average and transferred four-momenta are $P^\mu=(E,\bm 0)$ and $\Delta^\mu=(0,\bm\Delta)$, with $\bm p=-\bm\Delta/2$, $\bm p'=\bm\Delta/2$ and
\begin{align}
	E^2=m^2+\frac{\bm\Delta^2}{4}=m^2-\frac t4,
	\qquad
	t=-\bm\Delta^2=4(m^2-E^2).
\end{align}

\vspace{0.3cm}
\textit{\textbf{{Spinor identities}}}:
We use the Dirac spinors
\begin{align}
	u(p,s)=\sqrt{E_p+m}\,
	\begin{pmatrix}\chi_s\\[2pt] \dfrac{\bm\sigma\cdot\bm p}{E_p+m}\,\chi_s\end{pmatrix},
	\qquad
	(\bm\sigma\cdot\bm a)(\bm\sigma\cdot\bm b)=\bm a\cdot\bm b+i\bm\sigma\cdot(\bm a\times\bm b).
\end{align}
For $\bm p=-\bm\Delta/2$ and $\bm p'=\bm\Delta/2$ one has $(\bm\sigma\cdot\bm p')(\bm\sigma\cdot\bm p)=-\bm\Delta^2/4$, because $\bm p'\times\bm p=0$. Therefore
\begin{align}
	\bar u(p',s')u(p,s)&=\big[(E+m)+(E-m)\big]\delta_{s's}=2E\,\delta_{s's},\nonumber\\
	\bar u(p',s')\gamma^0u(p,s)&=\big[(E+m)-(E-m)\big]\delta_{s's}=2m\,\delta_{s's},\nonumber\\
	\bar u(p',s')\gamma^iu(p,s)&=\tfrac12\Delta^j\chi_{s'}^\dagger[\sigma^j,\sigma^i]\chi_s=-i\epsilon^{ijk}\Delta^j\chi_{s'}^\dagger\sigma^k\chi_s .
\end{align}
The Gordon identity reads $\bar u'\,i\sigma^{\mu\rho}\Delta_\rho u=\bar u'(2m\gamma^\mu-2P^\mu)u$. Since the Fourier transform in Sec.~\ref{sec:static} divides by $2E$, we define
\begin{align}
	\mathcal T_{\mu\nu}(\bm\Delta)\equiv\frac{1}{2E}\langle p',s'|T_{\mu\nu}(0)|p,s\rangle,
	\qquad
	T_{\mu\nu}(\bm r)=\int\frac{d^3\Delta}{(2\pi)^3}\,e^{-i\bm\Delta\cdot\bm r}\,\mathcal T_{\mu\nu}(\bm\Delta).
\end{align}

\vspace{0.3cm}
\textit{\textbf{{Energy density}:}}
For $\mu=\nu=0$ the four terms of Eq.~\eqref{eq:param} are $AE^2/m\cdot\bar u'u$, $\ \frac{JE}{m}\,\bar u'i\sigma^{0\rho}\Delta_\rho u$, $\ -\frac{tD}{4m}\,\bar u'u$ and $\kappa m\bar c\,\bar u'u$. The Gordon identity gives $\bar u'i\sigma^{0\rho}\Delta_\rho u=4m^2-4E^2=t$. After division by $2E$ and with $E^2=m^2-t/4$,
\begin{equation}
	\mathcal T_{00}=\frac{AE^2}{m}+\frac{Jt}{2m}-\frac{tD}{4m}+\kappa m\bar c
	=m\big(A+\kappa\bar c\big)-\frac{t}{4m}\big(A-2J+D\big),
\end{equation}
which is Eq.~\eqref{eq:epsp} for $\varepsilon$.

\vspace{0.3cm}
\textbf{\textit{{Stress tensor}:}}
Since $P^i=0$, only the $D$ and $\bar c$ terms contribute to $T_{ij}$:
\begin{equation}
	\mathcal T_{ij}(\bm\Delta)=\frac{D}{4m}\big(\Delta^i\Delta^j-\delta_{ij}\bm\Delta^2\big)-\kappa m\bar c\,\delta_{ij}.
\end{equation}
Using $\Delta^i\Delta^j\to-\partial_i\partial_j$ and $\bm\Delta^2\to-\nabla^2$, the stress tensor becomes
\begin{equation}
	T_{ij}(\bm r)=\frac{1}{4m}\big(-\partial_i\partial_j+\delta_{ij}\nabla^2\big)\widetilde D-\kappa m\,\widetilde{\bar c}\,\delta_{ij}.
\end{equation}
For a spherically symmetric function $f(r)$, $\partial_i\partial_jf=\delta_{ij}f'/r+\hat r_i\hat r_j(f''-f'/r)$ and $\nabla^2f=f''+2f'/r$. Also $\nabla^2\widetilde D=[tD]_{\rm FT}$. Hence
\begin{equation}
	T_{ij}=\hat r_i\hat r_j\Big[-\frac{1}{4m}\Big(\widetilde D''-\frac{\widetilde D'}{r}\Big)\Big]
	+\delta_{ij}\Big[\frac{1}{4m}\Big(\widetilde D''+\frac{\widetilde D'}{r}\Big)-\kappa m\,\widetilde{\bar c}\Big].
\end{equation}
Matching to $T_{ij}=(\hat r_i\hat r_j-\frac13\delta_{ij})s+\delta_{ij}p$ identifies $s$ with the coefficient of $\hat r_i\hat r_j$ and $p-s/3$ with that of $\delta_{ij}$, so that
\begin{equation}
	s=-\frac{1}{4m}\Big(\widetilde D''-\frac{\widetilde D'}{r}\Big),
	\qquad
	p=\frac{1}{6m}\nabla^2\widetilde D-\kappa m\,\widetilde{\bar c}=\Big[\frac{t}{6m}D\Big]_{\rm FT}-\kappa m\,\widetilde{\bar c}.
\end{equation}
The expressions for $p_r=p+\frac23s$ and $p_t=p-\frac13s$ in Eq.~\eqref{eq:prpt} follow directly. The divergence of the $D$ part vanishes, $\partial_i(-\partial_i\partial_j+\delta_{ij}\nabla^2)\widetilde D=0$, so only the $\bar c$ term survives and gives Eq.~\eqref{eq:div}. For a spherically symmetric tensor this divergence also reads $\partial_iT_{ij}=\hat r_j\big[p_r'+2(p_r-p_t)/r\big]$.

\vspace{0.3cm}
\textbf{\textit{{Energy flux and angular momentum density}:}}
For $T^{0i}$ with $P^i=0$ only the $J$ term contributes. By the Gordon identity, $\bar u'i\sigma^{i\rho}\Delta_\rho u=2m\,\bar u'\gamma^iu$, so $\mathcal T^{0i}=\frac12J\,\bar u'\gamma^iu$. For spin projection $+1/2$ along $\hat z$, $\chi_{s'}^\dagger\sigma^k\chi_s=\hat z^k$, which gives $\mathcal T^{0i}=-\frac i2J\,\epsilon^{ijk}\Delta^j\hat z^k$. With $\Delta^j\to i\partial_j$,
\begin{equation}
	T^{0i}(\bm r)=\frac12\epsilon^{ijk}\partial_j\widetilde J\,\hat z^k=\frac12\widetilde J'(r)\,(\hat{\bm r}\times\hat{\bm z})^i .
\end{equation}
The $z$ component of $\bm r\times\bm T^0$ is $-\frac12r\widetilde J'\sin^2\theta$, and $\langle\sin^2\theta\rangle=2/3$ gives $\rho_J=-\frac13r\widetilde J'$. The normalization follows from $\int r^3\widetilde J'dr=-3\int r^2\widetilde J\,dr$ (vanishing boundary term):
\begin{equation}
	\int d^3r\,\rho_J=4\pi\int_0^\infty dr\,r^2\widetilde J=J(0).
\end{equation}

\vspace{0.3cm}
\textbf{\textit{{Spatial integrals and radii}:}}
Let $p_r^{(D)}=\widetilde D'/(2mr)$ be the $D$ part of the radial pressure. Integrating by parts (vanishing boundary terms) and using $4\pi\int dr\,r^2\widetilde D=D(0)$,
\begin{equation}
	\int d^3r\,p_r^{(D)}=-\frac{2\pi}{m}\int_0^\infty dr\,\widetilde D,
	\qquad
	\int d^3r\,r^2p_r^{(D)}=-\frac{6\pi}{m}\int_0^\infty dr\,r^2\widetilde D=-\frac{3}{2m}D(0).
\end{equation}
With $\int_0^\infty dr\,\sin(kr)/r=\pi/2$, one finds $\int_0^\infty dr\,\widetilde D=\frac{1}{8\pi}\int_{-\infty}^0dt\,D(t)$, so that
\begin{equation}
	\int d^3r\,p_r^{(D)}=-\frac{1}{4m}\int_{-\infty}^0dt\,D(t),
	\qquad
	\langle r^2\rangle_{\rm mech}=\frac{6D(0)}{\int_{-\infty}^0dt\,D(t)} .
\end{equation}
For the radii we use $\int d^3r\,r^2\widetilde f=6f'(0)$ with $f'(0)=df/dt|_{t=0}$, which follows from $r^2e^{-i\bm\Delta\cdot\bm r}=-\nabla^2_\Delta e^{-i\bm\Delta\cdot\bm r}$ and $f(-\bm\Delta^2)=f(0)-f'(0)\bm\Delta^2+\dots$. For a $p$-pole $G(t)=G(0)/(1-g_pt)^p$ one has $G'(0)=G(0)g_pp$ and
\begin{equation}
	\int_{-\infty}^0dt\,G=\frac{G(0)}{g_p(p-1)}\ (p>1),
	\qquad
	\int_{-\infty}^0dt\,t\,G=-\frac{G(0)}{g_p^2(p-1)(p-2)}\ (p>2).
\end{equation}
For the $D$-term the first integral gives $\langle r^2\rangle_{\rm mech}=6\,g_p^D(p^D-1)$.

	\end{document}